\pdfoutput=1
\PassOptionsToPackage{table}{xcolor}

\documentclass[journal]{IEEEtran}

\usepackage[T1]{fontenc}
\usepackage{cite}
\usepackage{amsmath,amssymb,amsfonts}
\usepackage{algorithmic}
\usepackage{graphicx}
\usepackage{textcomp}

\usepackage{xcolor}
\usepackage{placeins}
\usepackage{array}
\usepackage[english]{babel}
\usepackage{url}

\usepackage{multirow}
\usepackage{makecell}
\usepackage{tabularx}
\usepackage{booktabs}
\expandafter\let\csname c@tblerows\endcsname\rownum

\usepackage[
    acronym,
    nonumberlist,
    style=index
]{glossaries-extra}

\setabbreviationstyle[acronym]{long-short}

\newacronym{af}{AF}{Application Function}
\newacronym{aiml}{AI/ML}{Artificial Intelligence/Machine Learning}
\newacronym{amf}{AMF}{Access and Mobility Management Function}
\newacronym{app}{APP}{Application Layer}
\newacronym{ausf}{AUSF}{Authentication Server Function}

\newacronym{bbu}{BBU}{Baseband Unit}

\newacronym{cran}{C-RAN}{Cloud RAN or Centralized RAN}
\newacronym{capex}{CapEx}{Capital Expenditure}
\newacronym{cho}{CHO}{Conditional Handover}
\newacronym{cnn}{CNN}{Convolutional Neural Network}
\newacronym{cots}{COTS}{Commercial off-the-shelf}
\newacronym{cp}{CP}{Control Plane}
\newacronym{cu}{CU}{Central Unit}
\newacronym{cucp}{CU-CP}{\gls{cu} Control Plane}
\newacronym{cuup}{CU-UP}{\gls{cu} User Plane}

\newacronym{daps}{DAPS}{Dual Active Protocol Stack}
\newacronym{dc}{DC}{Dual Connectivity}
\newacronym{dl}{DL}{Downlink}
\newacronym{drl}{DRL}{Deep Reinforcement Learning}
\newacronym{du}{DU}{Distributed Unit}
\newacronym{dn}{DN}{Data Network}

\newacronym{eutra}{E-UTRA}{Evolved Universal Terrestrial Radio Access}
\newacronym{embb}{eMBB}{Enhanced Mobile Broadband}
\newacronym{enb}{eNB}{eNodeB}

\newacronym{ga}{GA}{Genetic Algorithm}
\newacronym{gnn}{GNN}{Graph Neural Networks}
\newacronym{gtpu}{GTP-U}{General Packet Radio Service Tunneling Protocol User Plane}
\newacronym{gops}{GOPS}{Giga Operations Per Second}

\newacronym{iot}{IoT}{Internet of Things}
\newacronym{ip}{ip}{Internet Protocol}

\newacronym{kpi}{KPI}{Key Performance Indicator}

\newacronym{l1}{L1}{Layer 1}
\newacronym{l2}{L2}{Layer 2}
\newacronym{l3}{L3}{Layer 3}
\newacronym{leo}{LEO}{Low Earth Orbit}
\newacronym{lte}{LTE}{Long Term Evolution}
\newacronym{ltm}{LTM}{\gls{l1}/\gls{l2} Triggered Mobility}
\newacronym{los}{LOS}{Line-of-Sight}

\newacronym{mac}{MAC}{Medium Access Control}
\newacronym{mcs}{MCS}{Modulation and Coding Scheme}
\newacronym{meo}{MEO}{Medium Earth Orbit}
\newacronym{milp}{MILP}{Mixed-Integer Linear Programming}
\newacronym{mmtc}{mMTC}{massive Machine-Type Communication}
\newacronym{mno}{MNO}{Mobile Network Operator}
\newacronym{mms}{MMS}{Multimedia Messaging Service}
\newacronym{mimo}{MIMO}{Multiple Input Multiple Output}

\newacronym{ng}{NG}{Next-Generation}
\newacronym{ngc}{NG-C}{NG Control Plane}
\newacronym{ngu}{NG-U}{NG User Plane}
\newacronym{nr}{NR}{New Radio access technology (for 5G)}
\newacronym{nssf}{NSSF}{Network Slice Selection Function}
\newacronym{ntn}{NTN}{Non-Terrestrial Networks}
\newacronym{nwdaf}{NWDAF}{Network Data Analytics Function}
\newacronym{nfv}{NFV}{Network Function Virtualization}

\newacronym{ofdm}{OFDM}{Orthogonal Frequency-Division Multiplexing}

\newacronym{pcf}{PCF}{Policy Control Function}
\newacronym{pdcp}{PDCP}{Packet Data Convergence Protocol}
\newacronym{phy}{PHY}{Physical layer}
\newacronym{prb}{PRB}{Physical Resource Block}

\newacronym{qos}{QoS}{Quality of Service}
\newacronym{qpsk}{QPSK}{Quadrature Phase Shift Keying}

\newacronym{ran}{RAN}{Radio Access Network}
\newacronym{rb}{RB}{Resource Block}
\newacronym{rf}{RF}{Radio frequency}
\newacronym{rh}{RH}{Radio Head}
\newacronym{ric}{RIC}{RAN Intelligent Controller}
\newacronym{rlc}{RLC}{Radio Link Control}
\newacronym{rrc}{RRC}{Radio Resource Control}
\newacronym{rnn}{RNN}{Recurrent Neural Network}
\newacronym{rru}{RRU}{Remote Radio Unit}
\newacronym{rtt}{RTT}{Round-Trip Time}
\newacronym{ru}{RU}{Radio Unit}
\newacronym{rsrp}{RSRP}{Reference Signal Received Power}
\newacronym{rssi}{RSSI}{Received Signal Strength Indicator}
\newacronym{rsrq}{RSRQ}{Reference Signal Received Quality}

\newacronym{sdap}{SDAP}{Service Data Adaptation Protocol}
\newacronym{sdu}{SDU}{Service Data Unit}
\newacronym{smf}{SMF}{Session Management Function}
\newacronym{smo}{SMO}{Service Management and Orchestration Framework}
\newacronym{sms}{SMS}{Short Message Service}
\newacronym{sinr}{SINR}{Signal to Interference plus Noise Ratio}
\newacronym{sr}{SR}{Scheduling Request}
\newacronym{sdn}{SDN}{Software Defined Networking}
\newacronym{ssc}{SSC}{Session and service continuity}

\newacronym{tco}{TCO}{Total Cost Ownership}
\newacronym{tip}{TIP}{Telecom Infra Project}
\newacronym{ttt}{TTT}{Time to Trigger}

\newacronym{udm}{UDM}{Unified Data Management}
\newacronym{ue}{UE}{User Equipment}
\newacronym{ul}{UL}{Uplink}
\newacronym{up}{UP}{User Plane}
\newacronym{upf}{UPF}{User Plane Function}
\newacronym{urllc}{URLLC}{Ultra-Reliable Low-Latency Communications}

\newacronym{vran}{vRAN}{Virtualized RAN}

\usepackage[hidelinks]{hyperref}

\newcounter{algorithm}
\newtheorem{theorem}{Theorem}
\newtheorem{definition}{Definition}

\graphicspath{{figures/}}

\begin{document}
\bstctlcite{IEEEexample:BSTcontrol}

\title{Coupled versus Decoupled UPF Anchoring for Mobile URLLC Users in Open RAN}

\author{Felipe~de~Sousa~Nobre,
        Flávio~Geraldo~Coelho~Rocha,
        and~Rodrigo~Pinto~Lemos%
\thanks{This work has been submitted to the IEEE for possible publication. Copyright may be transferred without notice, after which this version may no longer be accessible.}%
\thanks{This study was financed in part by the Coordenação de Aperfeiçoamento de Pessoal de Nível Superior - Brasil (CAPES) -- Finance Code 001.}%
\thanks{The authors are with the Universidade Federal de Goiás (UFG), Goiânia, GO, Brazil (corresponding author: Felipe de Sousa Nobre, e-mail: felipe.nobre@discente.ufg.br).}%
}

\maketitle

\begin{abstract}
Meeting the latency requirements of Ultra-Reliable Low-Latency Communications remains challenging in fifth-generation networks, particularly in disaggregated open Radio Access Network deployments, where user mobility and the anchoring of radio access and core functions both affect latency. This article formulates coupled and decoupled User Plane Function anchoring models that jointly assign user equipments to Radio Unit, Distributed Unit, and Central Unit chains and to a User Plane Function site under latency, computational capacity, and physical resource block constraints. In the coupled model the User Plane Function follows the selected path, whereas in the decoupled model it can be re-anchored independently. The models are evaluated with mixed-integer linear programming, capacity-unaware greedy policies, and a Genetic Algorithm controller with capacity and temporal repair. With 20 user equipments and a near-zero re-anchoring interruption, decoupled anchoring lowered the mean effective latency in all 20 paired scenarios, by 0.32~ms with mixed-integer linear programming and 0.39~ms with the Genetic Algorithm; with a 100~ms interruption, the reduction grew to about 3~ms. In the decoupled model with a near-zero interruption, the Genetic Algorithm averaged 2.23~s per sixty-step rollout with 6.49~ms mean effective latency, against 22.44~s and 7.53~ms for mixed-integer linear programming, that is, 10.1 times faster with 13.8\% lower latency. On a 16-radio-unit layout, the controller's mean decision time stayed below the 0.5~s control step up to the largest load served within a 0.1\% drop allowance, whereas exact optimization exceeded it from 10 user equipments onward.
\end{abstract}


\section{INTRODUCTION}
\label{sec:intro}

\IEEEPARstart{E}{ven}  though 5G was first commercially deployed in 2019, some use cases still face real-world implementation challenges. That is the case of \gls{urllc} \cite{maghsoudniaUltraReliableLowLatency5G2024}. 3GPP defined stringent \gls{urllc} targets: a user plane latency of 0.5~ms for both uplink and downlink, and a reliability of $1-10^{-5}$ for a 32-byte packet delivered within 1~ms \cite{3gppTR38913r19}.

In terms of architectural choices, the Open RAN architecture by O-RAN Alliance has changed how mobile networks are built and operated \cite{lacavaProgrammableCustomizedIntelligence2024,bonatiIntelligenceLearningORAN2021,poleseUnderstandingORANArchitecture2023}, since it has disrupted the classical approach by adopting the principles of \gls{ran} disaggregation, standardization of open interfaces, virtualization of network functions, interoperability between equipment of different vendors and deployment of intelligent algorithms to control and boost \gls{ran} performance \cite{lacavaProgrammableCustomizedIntelligence2024, bonatiIntelligenceLearningORAN2021}. 

Open RAN enables programmable control loops through the Near-Real Time \gls{ric}, which is performed with xApps that work on timescales between 10~ms and 1~s \cite{o-ranallianceTS1039822024}. In this context, this work designs handover-aware assignment models and a causal controller that targets one decision per 0.5~s control step, and measures where that target holds as the load grows. The present work evaluates the proposed models through simulation, whereas their  xApp implementation remains a follow-up future work, as well as the use of \gls{aiml} models.

\subsection{RELATED WORK}
This article compares two system models, coupled and decoupled \gls{upf} anchoring, for 5G mobility scenarios using \gls{milp}, greedy heuristics, and a \gls{ga} controller. We address two research questions: (1) Under \gls{ue} mobility, per-\gls{ru} \gls{prb} limits and pooled computational capacity, how does allowing the \gls{upf} to be re-anchored independently of the \gls{ran} chain change the effective latency and the mobility events, and how does this depend on the interruption caused by a re-anchoring? (2) Can a causal heuristic controller decide within the 0.5~s control step at loads where exact causal optimization cannot, and what does it cost in solution quality relative to offline and causal \gls{milp} references? Table~\ref{tab:literaturecomparison} presents a literature comparison between this work and related work, where mobility indicates that \gls{ue} movement and its handover or relocation costs are modeled; causal indicates that decisions do not use future network state; \gls{prb} feasibility requires \gls{prb} demand per \gls{ue} against an \gls{ru} budget; and exact comparison indicates that a non-exact method is evaluated against an integer programming solution on the same instances. Partial support is marked with $\circ$.

The placement of the \gls{upf} considering user mobility was mostly studied from the core network side. Leyva-Pupo \textit{et al.} \cite{leyva-pupoOptimalPlacementUser2019} formulated \gls{upf} placement as a \gls{milp}, considering backup \glspl{upf} for reliability and statistical mobility that penalizes expected relocations.  In \cite{leyva-pupoFrameworkJointPlacement2019}, the \gls{upf} placement was jointly decided with the placement of edge service infrastructure. In \cite{leyva-pupoDynamicSchedulingOptimal2020}, the reconfiguration of \gls{upf} placement over time was considered, solving the problem with an integer linear programming model to determine optimal placement and a scheduling mechanism to determine the best re-computation time. And in \cite{leyva-pupoDynamicUPFPlacement2022} the authors expanded the model to \gls{upf} chains, comparing a proposed heuristic to the optimal solution and greedy baselines.  In \cite{leyva-pupoIntelligentScheduling5G2023}, the scheduling rule was replaced by machine learning models that predict latency violations 60~s ahead to decide when to recompute the placement. Chen \textit{et al.} \cite{chenJointOptimizationUPF2024} formulated an optimization problem, as a \gls{milp}, to jointly solve \gls{upf} placement and traffic routing, and Gouaouri \textit{et al.} \cite{gouaouriHybridGAGameTheoreticApproach2026} also tackle the joint \gls{upf} placement and traffic routing problem, using \gls{milp} and \gls{ga}. Sasithong \textit{et al.} \cite{sasithongUserPlaneFunction2025} used \gls{drl} techniques to place \glspl{upf} based on vehicle positions and their speed. In those works, however, the access network is represented by fixed gNBs or aggregated traffic, so \gls{prb} contention, \gls{ue}--\gls{ru} association and \gls{du}/\gls{cu} assignment are not part of their models.

On the \gls{ran} side, Hojeij \textit{et al.} \cite{hojeijFlexibleAssociationPlacement2024,hojeijFlexibleAssociationPlacement2025} jointly decided \gls{ue}--\gls{ru} association and \gls{du}/\gls{cu} placement as an integer linear program under computational capacity and fronthaul/midhaul latency constraints, and compared it with a sequential heuristic and a \gls{rnn} model. Then, they shifted the problem to energy consumption minimization comparing the exact solution with a \gls{gnn}-based heuristic \cite{hojeijEnergyEfficientPlacementAssociation2025}. Sousa \textit{et al.} \cite{sousaRecursosNaBorda2025} solved \gls{ue} admission, association, and \gls{du}/\gls{cu} placement with integer programming and a \gls{ga}. The computational cost model of these works, and also of this article, is based on \cite{sarikayaPlacement5GRAN2021,CanFineGrainedFunctional,mondalOpticalFrontMidHaul2022}. However, all of them optimize a single snapshot of the network, and \cite{hojeijFlexibleAssociationPlacement2024,hojeijFlexibleAssociationPlacement2025,sousaRecursosNaBorda2025} point to user mobility as future work. Joda \textit{et al.} \cite{jodaDeepReinforcementLearningBased2022} also jointly decided \gls{ue}--\gls{ru} association and \gls{cu}/\gls{du} placement, using \gls{drl} to reduce user delay and deployment cost as users move, but without modeling handover or migration costs. The reconfiguration of \gls{cu} and \gls{du} locations over time was considered by Murti \textit{et al.} \cite{murtiDeepReinforcementLearning2024}, who used \gls{drl} to select the functional split, the location, and computing resources of the virtualized \gls{cu} and \gls{du}, and the routing path for each gNB dataflow. More recently, Tran \textit{et al.} \cite{tranNextgenerationORANEdge2026} formulated the joint placement and migration of \gls{du} and \gls{cuup} functions as a \gls{milp} problem that minimizes energy consumption, comparing it with a heuristic approach. In \cite{murtiDeepReinforcementLearning2024,tranNextgenerationORANEdge2026}, reconfiguration follows traffic demand rather than \gls{ue} movement, and none of these works accounts for the handover cost that moving users impose on the \gls{ran}. The topology and radio and computational parameters of this article follow \cite{hojeijFlexibleAssociationPlacement2024,sousaRecursosNaBorda2025}; this work adds mobility, handover pricing, and \gls{upf} anchoring.

Handover, in turn, is usually treated as a radio problem. Lee \textit{et al.} \cite{leeIntelligentDualActive2022} used \gls{drl} to control \gls{daps} handover under blockage, and Lacava \textit{et al.} \cite{lacavaProgrammableCustomizedIntelligence2024} trained an offline reinforcement learning agent with a \gls{cnn} on ns-O-RAN data in a traffic steering handover-aware xApp. Goh \textit{et al.} \cite{gohHandoverDelayAnalysis2025} measured mean handover interruption times between 42.6 and 47.4~ms in standalone 5G, and Orsino \textit{et al.} \cite{orsinoReducingHandoverInterruption2025} report between 50 and 90~ms for \gls{l3} handover in a well-tuned network, which \gls{ltm} reduces to about 20 to 30~ms. Together with the \gls{upf} works above, these works show that both \gls{ran} handovers and \gls{upf} relocations have a cost, but they do not decide the placement of \gls{ran} functions and \gls{upf} together.

The closest work to ours is from Harutyunyan \textit{et al.} \cite{harutyunyanLatencyMobilityAware2022}, in which the authors formulated a \gls{milp} and a heuristic for a joint \gls{ue}--\gls{du} association, service function chains placement, and resource allocation, while minimizing inter-\gls{cu} handovers, provisioning costs, or end-to-end latency. However, \gls{ue}--\gls{du} association follows a coverage radius, \glspl{prb} are assumed to be sufficient, no \gls{upf} is placed.

Other learning-based approaches were also proposed, e.g., NetMind \cite{liNetMindAdaptiveRAN2024} uses \gls{drl} to place \gls{du}, \gls{cuup}/\gls{cucp} and \gls{upf} function chains to minimize power consumption, but requests arrive without \gls{ue} movement  and neither \gls{ue}--\gls{ru} association nor \glspl{prb} are decided. Wang \textit{et al.} \cite{wangEdgeenhancedGraphNeural2022} jointly placed \glspl{du} and \glspl{cu} and provisioned lightpaths in optical X-haul 5G \gls{ran} using edge-enhanced \gls{gnn} combined with \gls{drl}, comparing with an integer linear programming model for the optimal solution. Other works optimize related, but different, decisions: Mollahasani \textit{et al.} \cite{mollahasaniDynamicCUDUSelection2021} used two nested actor-critic \gls{drl} agents to decide whether resource allocation runs at the \gls{cu} or the \gls{du}, achieving latency and throughput gains; Filali \textit{et al.} \cite{filaliCommunicationComputationORAN2022} used \gls{drl} to slice communication and computation resources for \gls{urllc} devices; and Tamim \textit{et al.} \cite{tamimIntelligentORANTraffic2023} used machine learning-based traffic steering to predict network congestion and reduce expected queueing delay.

To the best of our knowledge, none of these works combines in the same evaluation: (i) \gls{prb} contention per \gls{ue} and the assignment of a \gls{ran} chain and \gls{upf} site; (ii) a comparison between coupled and decoupled \gls{upf} anchoring over the same mobility trajectories and across re-anchoring interruption times; (iii) causal decisions, with offline solutions used only as reference; (iv) a comparison of runtime, latency, mobility events, and drops between a heuristic and exact formulations on the same instances; and (v) the load that each layout supports within a drop allowance, and the runtime of the controller as it approaches that load. Table~\ref{tab:literaturecomparison} compares the modeled features.

\rowcolors{2}{gray!35}{white}
\begin{table*}
    \setlength{\extrarowheight}{2.5pt}
    \centering
    \caption{Related work comparison ($\checkmark$: modeled; $\circ$: partially; blank: not modeled)}
    \begin{tabular}{ccccccccc}
        \toprule
        \textbf{Ref.} & \textbf{Mobility/HO} & \textbf{UPF} & \textbf{DU/CU} & \textbf{UE--RU} & \textbf{PRB feasibility} & \textbf{Compute capacity} & \textbf{Causal} & \textbf{Exact comparison} \\
        \midrule
        \cite{lacavaProgrammableCustomizedIntelligence2024} & $\checkmark$ & & & $\checkmark$ & $\circ$ & & $\checkmark$ & \\
        \cite{leyva-pupoOptimalPlacementUser2019} & $\circ$ & $\checkmark$ & & &  &$\circ$ & & \\
        \cite{leyva-pupoDynamicSchedulingOptimal2020} & $\checkmark$  & $\checkmark$ & & & & $\checkmark$  & $\checkmark$ & \\
        \cite{leyva-pupoDynamicUPFPlacement2022} & $\checkmark$ & $\checkmark$ & & & & $\checkmark$  & $\checkmark$ & $\checkmark$ \\
        \cite{leyva-pupoIntelligentScheduling5G2023} & $\checkmark$ & $\checkmark$ & & & & $\checkmark$  & $\checkmark$ & \\
        \cite{chenJointOptimizationUPF2024} & & $\checkmark$ & & & & $\checkmark$ & & $\circ$ \\
        \cite{gouaouriHybridGAGameTheoreticApproach2026} & & $\checkmark$ & & & & $\checkmark$ & &  \\
        \cite{sasithongUserPlaneFunction2025} & $\circ$ & $\checkmark$ & & & &  & $\checkmark$ &  \\
        \cite{hojeijFlexibleAssociationPlacement2024,hojeijFlexibleAssociationPlacement2025} & & & $\checkmark$ & $\checkmark$ & $\checkmark$ & $\checkmark$ & & $\checkmark$ \\
        \cite{hojeijEnergyEfficientPlacementAssociation2025} & & & $\checkmark$ & $\checkmark$ & $\checkmark$ & $\checkmark$ & & $\checkmark$ \\
        \cite{sousaRecursosNaBorda2025} & & & $\checkmark$ & $\checkmark$ & $\checkmark$ & $\checkmark$ & & $\checkmark$ \\
        \cite{jodaDeepReinforcementLearningBased2022} & $\circ$ & & $\checkmark$ & $\checkmark$ & $\checkmark$  & $\checkmark$  & $\checkmark$ &  \\
        \cite{murtiDeepReinforcementLearning2024} & & & $\checkmark$ & & & $\checkmark$ & $\checkmark$ & $\circ$ \\
        \cite{tranNextgenerationORANEdge2026} & & & $\checkmark$ & & & $\checkmark$ & $\checkmark$ & $\checkmark$ \\
        \cite{leeIntelligentDualActive2022} & $\checkmark$ & & & $\checkmark$ & & & $\checkmark$ & \\
        \cite{harutyunyanLatencyMobilityAware2022} & $\checkmark$ & & $\circ$ & $\circ$ & & $\checkmark$ & $\checkmark$ & $\checkmark$ \\
        \cite{liNetMindAdaptiveRAN2024} & & $\checkmark$ & $\checkmark$ & & & $\checkmark$ & $\checkmark$ & $\circ$ \\
        \midrule
        \textbf{This research} & $\checkmark$ & $\checkmark$ & $\checkmark$ & $\checkmark$ & $\checkmark$ & $\checkmark$ & $\checkmark$ & $\checkmark$ \\
        \bottomrule
    \end{tabular}
    \label{tab:literaturecomparison}
\end{table*}

The main contributions of this article are as follows:

\begin{itemize}
    \item \gls{milp} formulated coupled and decoupled \gls{upf} anchoring models that assign each \gls{ue} to a \gls{ran} chain and a \gls{upf} site under  propagation latency, \gls{ran} handovers and \gls{upf} re-anchoring, per-\gls{ru} \gls{prb} contention, and computational-resource capacities, with an NP-hardness proof.

    \item A causal controller for the near-real-time \gls{ric} timescale that combines a greedy seed, a \gls{ga} search, joint capacity repair across all \glspl{ue} to obtain capacity-feasible assignments, and a temporal repair procedure  that limits unnecessary mobility events, together with an ablation that quantifies what each component contributes.

    \item A matched comparison of the proposed controller with offline and causal \gls{milp} references and capacity-unaware greedy policies over the same mobility trajectories, for both coupled and decoupled anchoring, in terms of effective latency, handovers, and \gls{upf} re-anchors, drops, objective gap, and decision time.

    \item  The load that 4-, 16-, and 25-\gls{ru} layouts serve within a 0.1\% allowance for  radio-forced and controller-caused drops, and the controller's decision time as the load approaches that limit, compared with exact causal optimization on the 16-\gls{ru} layout.

\end{itemize}

The rest of this article is organized as follows: Section~\ref{sec:background} presents background on 5G, Open RAN, \gls{urllc}, and handover management. Section~\ref{sec:model} presents the system model and methods. Section~\ref{sec:results} presents the simulation setup and results, Section~\ref{sec:analysis} analyzes them, and Section~\ref{sec:conclusion} concludes the article.



\section{BACKGROUND}
\label{sec:background}


\subsection{5G NETWORKS}

5G was commercially launched in the first half of 2019. The new standard introduced significant improvement in various \glspl{kpi} \cite{haqueComprehensiveSurvey5G2025}. It also defined standards and requirements for three major service types: \gls{urllc}, \gls{embb} and \gls{mmtc} \cite{lacavaProgrammableCustomizedIntelligence2024, haqueComprehensiveSurvey5G2025,pana5GRadioAccess2022}. Furthermore, it took Access Network disaggregation one step further with \gls{cu} and \gls{du} split \cite{bonatiIntelligenceLearningORAN2021, poleseUnderstandingORANArchitecture2023, lacavaProgrammableCustomizedIntelligence2024}, as defined in 3GPP TS 38.401 \cite{3gppTS38401r19}.

The 5G System architecture is designed to support data connectivity and services, enabling deployments to leverage \gls{nfv} and \gls{sdn}. Key principles include separating the \gls{up} from the \gls{cp} to allow independent scalability and flexible deployment, modularized function design, and minimizing dependencies between the 5G Access and Core Networks \cite{3gppTS23501r19}. 3GPP TS 38.401 \cite{3gppTS38401r19} presents important definitions regarding the relationship between cells, \glspl{du}, \glspl{cu}, and gNBs, which are relevant because the candidate paths in the proposed system model follow them. In particular, one \gls{du} may support one or multiple cells, but each cell is supported by only one \gls{du}. A gNB may consist of one \gls{cu} and one or more \glspl{du}, with the connection between the \gls{cu} and the \gls{du} established through the F1 interface. In addition, one \gls{du} is connected to only one \gls{cu}, although implementations may allow connections to multiple \glspl{cu} for resiliency.

3GPP TR 38.801 \cite{3gppTS38801Study2017} introduces the possibility of splitting the base station, i.e., gNB, into 8 different functional splits \cite{larsenSurveyFunctionalSplits2019}. The \gls{ru} comprises \gls{rf} and low-\gls{phy}; \gls{du} comprises high-\gls{phy}, \gls{mac} and \gls{rlc}; and \gls{cu} comprises \gls{pdcp}, \gls{sdap} and \gls{rrc} \cite{bonatiIntelligenceLearningORAN2021, poleseUnderstandingORANArchitecture2023}.

\subsection{ULTRA-RELIABLE LOW-LATENCY COMMUNICATIONS (URLLC)}
\gls{urllc} is possibly the most challenging to provide because of the stringent requirements of reliability and latency, and their applications include autonomous vehicles, remote surgery, and industrial automation; \gls{mmtc} provides scalable connectivity solutions for a massive number of devices in applications such as \gls{iot}; and \gls{embb} aims to support high data rate applications such as video streaming, online gaming, web access, video conferencing, and virtual reality \cite{3gppTS38300r19, haqueComprehensiveSurvey5G2025, maghsoudniaUltraReliableLowLatency5G2024, lacavaProgrammableCustomizedIntelligence2024}.

Several \glspl{kpi} are defined by 3GPP \cite{3gppTR38913r19}, such as reliability and user plane latency, which is defined as:

\begin{quote}
    The user plane latency is defined as the time it takes to successfully deliver an application layer packet/message from the radio protocol layer 2/3 \gls{sdu} ingress point to the radio protocol layer 2/3 \gls{sdu} egress point via the radio interface in both \gls{ul} and \gls{dl} directions.
\end{quote}

For \gls{urllc}, 3GPP \cite{3gppTR38913r19} clarifies that the value user plane latency of 0.5~ms for \gls{ul} and 0.5~ms for \gls{dl} should be considered an average user latency value and without a specific high reliability requirement. However, the general  \gls{urllc} reliability target is a packet error rate of $10^{-5}$ for one transmission of a 32~bytes packet within a user plane latency of 1~ms. Furthermore, \cite{ituITURM24100Minimum2017} specifies that the 1~ms user plane latency target assumes unloaded conditions, i.e., single user, for small IP packets, e.g., 0~byte payload plus IP header. When considering the whole communication path, end-to-end latency requirements for \gls{urllc} services vary widely, from below 2~ms (motion control) to 30~ms (road-side infrastructure backhaul) \cite{3gppTR388242019}, or from below 0.5~ms (motion control) to 100~ms (distributed voltage control in smart grid) \cite{3gppTS22104r19}.

The latency sources in a 5G system can be explained by following the journey of a packet, such as a ping request to an Internet host it starts in the application layer in the \gls{ue} to the gNB, then to the \gls{upf} in the Core, and finally to the \gls{dn} in the \gls{ul} direction. The corresponding ping reply follows the reverse path, from the \gls{dn} back to the \gls{ue}, in the \gls{dl} direction.

More specifically, the \gls{ue} \gls{app} sends the ping request down the protocol stack through the \gls{sdap}, \gls{pdcp}, and \gls{rlc} layers until it reaches the \gls{mac} layer. Before the packet can be transmitted to the gNB, the \gls{ue}'s \gls{mac} layer sends a \gls{sr} to the gNB's \gls{mac} layer through the \gls{phy} layer and through the radio interface. The gNB's \gls{mac} layer then responds with a \gls{ul} grant. After receiving this grant, the ping request proceeds through the \gls{mac} and \gls{phy} layers and is transmitted over the radio interface to the gNB. On the gNB side, the packet is processed upward through the \gls{phy}, \gls{mac}, \gls{rlc}, \gls{pdcp}, and \gls{sdap} layers before being forwarded to the Core through \gls{gtpu}. Since this is user-plane traffic, it is handled by the \gls{upf} and then forwarded to the Internet. The ping reply follows the reverse path in the \gls{dl} direction, from the Core back to the \gls{app} layer on the \gls{ue} side.

The user plane latency, therefore, accounts for the sum of the propagation latency, the queueing latency, and processing latency. The propagation latency is the time the information takes to travel through the physical channel, be it over-the-air or fiber. Queueing latency is the time measured from when the information arrives at processing unit to when it starts being processed. Processing latency is the time required for decision-making, data processing, protocol mechanisms, and configurations. In this work, the model focuses only on the propagation latency component of end-to-end latency. We also report an  effective latency, defined in Section~\ref{sec:results}, as the modeled propagation latency plus handover-interruption times charged to the step in which a transition occurs, averaged over connected \gls{ue}-steps. Interruption times are assumed constants taken from measurements in the literature, not quantities measured in this work.


\subsection{OPEN RAN AND RIC}

Open RAN architecture was created on top of 3GPP \gls{lte} and \gls{nr} \glspl{ran}, e.g., embracing and extending \gls{nr} functional split option 7 into 7.2x \cite{poleseUnderstandingORANArchitecture2023}. The choice to use split option 7.2x was related to the trade-off between cost and complexity of \gls{ru} against  latency and bandwidth \cite{poleseUnderstandingORANArchitecture2023,larsenSurveyFunctionalSplits2019}.

Besides the network functions already mentioned (\gls{ru}, \gls{du} and \gls{cu}), the Non-Real Time \gls{ric} and Near-Real Time \gls{ric} are Open RAN specified network functions. Both provide intelligence to the \gls{ran}, although with different specifications and requirements. The former is a logical function within \gls{smo} that runs third-party applications called rApps which can perform intelligent radio resource management function in non-real-time interval, i.e., greater than 1~s, such as policy-based guidance to Near-Real Time \gls{ric} applications. The latter is a logical function that enables near-real time control and optimization using third-party applications called xApps, which runs in near-real-time interval, i.e., between 10~ms and 1~s \cite{o-ranallianceTS1039822024}.


\subsection{HANDOVER MANAGEMENT}

Handover is defined by 3GPP as the process in which the radio access network changes the radio transmitters or radio access mode or radio system used to provide the bearer services, while maintaining a defined bearer service \gls{qos} \cite{3gppTR21905r19}. The performance of the handover in a particular deployment can be measured by some \glspl{kpi} such as handover frequency, handover success/failure rate, ping-pong handover rate (being ping-pong handover the change back and forth from base stations during a small time interval) and data latency \cite{tayyabSurveyHandoverManagement2019}.

A typical handover is triggered according to power measurements reported by the \gls{ue} to the gNB. 3GPP TS 38.331 \cite{3gppTS38331r19} specifies measurement report triggers, whereas 3GPP TS 38.215 \cite{3gppTS38215r19} specifies the power-related indicators used for these measurements. In this context, \gls{rsrp} is the average received power of the reference signal, excluding interference and noise; \gls{rssi} is the total received power, including noise and interference; and \gls{rsrq} is a signal-quality indicator calculated as the ratio between \gls{rsrp} and \gls{rssi}, and then multiplied by the number of resource blocks.

The A3 event \cite{3gppTS38331r19} can be used as a trigger to activate the handover procedure \cite{tayyabSurveyHandoverManagement2019}. This event is triggered if the measured power of the neighbor cell becomes better than the measured power of the serving cell plus an offset. In this case, the event is triggered if the \gls{rsrp} of neighbor cell is better than the serving cell power (\gls{rsrp} plus threshold) and if this condition is sustained for a time interval at least the \gls{ttt}. Then, the \gls{ue} sends the measurement report to the gNB, which initiates the handover procedure.

\section{SYSTEM MODEL}
\label{sec:model}

This section describes the system model as a whole, as well as how we modelled the coupled and decoupled \gls{upf} anchoring models. Also, it describes the implementation of \gls{milp}, greedy baselines and genetic algorithm.

\subsection{DEFINITIONS}

\begin{figure}
    \centering
    \includegraphics[width=\linewidth]{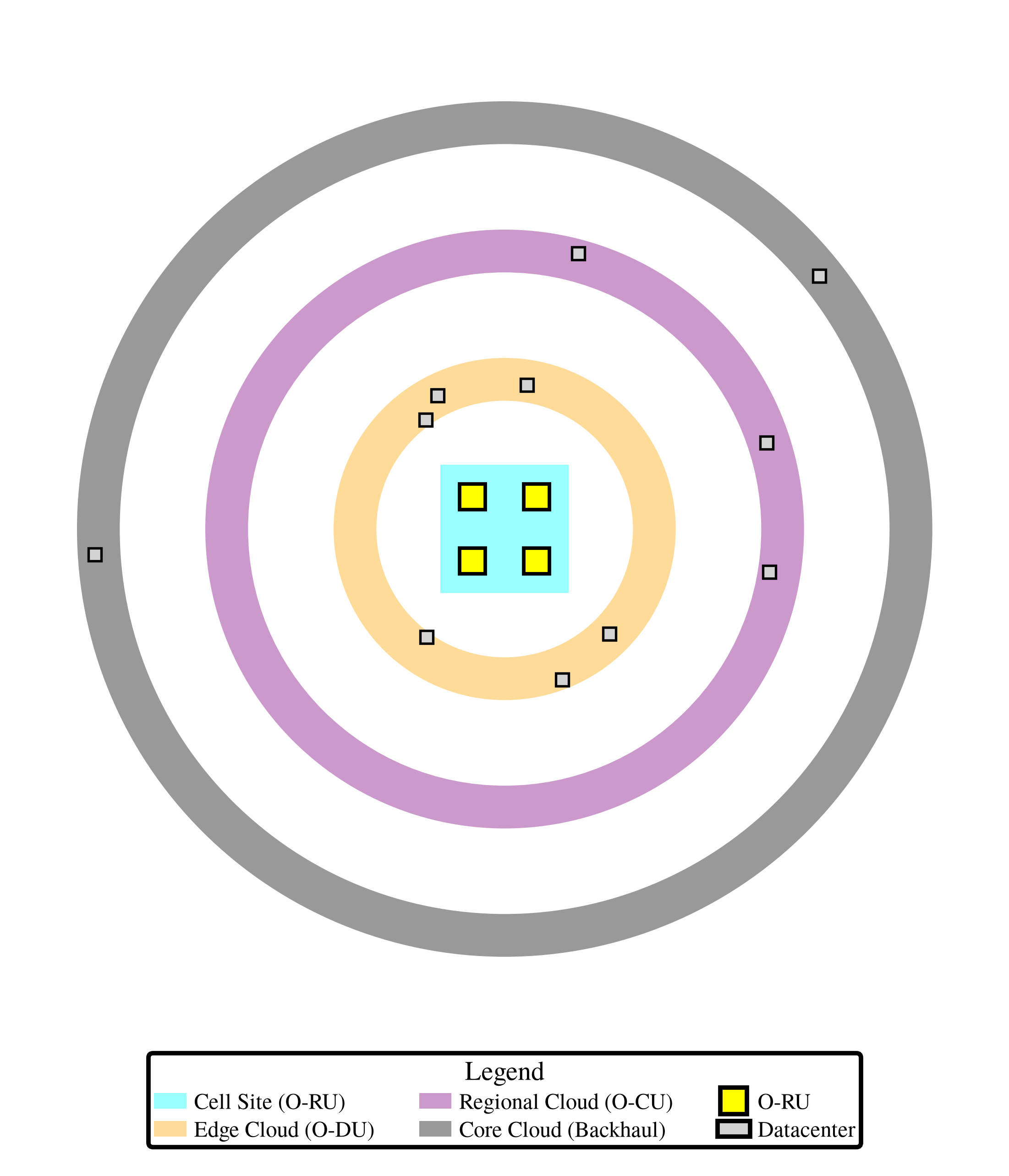}
    \caption{System model representation}
    \label{fig:systemmodel}
\end{figure}

The system is a 5G Open RAN composed of four different areas, as shown in Fig.~\ref{fig:systemmodel}: the cell site, the edge cloud site, the regional cloud site, and the core cloud site. The cell site is represented as a square of side \textit{L~km} that contains every \gls{ru} $r$, which comprises the set $\mathcal{R}$, located at a position $P_r = (x_r, y_r) \in [-L/2, L/2]^2$. Also in the cell site are located all \glspl{ue} $u \in \mathcal{U}$, and the location of a \gls{ue} $u$ is $P_u = (x_u, y_u) \in [-L/2, L/2]^2$. Each \gls{ue} $u$ is within reach of any \gls{ru} $r$, however, once the connection is established, each $u$ can only be connected to one \gls{ru}. This association is captured by the binary variable $z^{RU}_{u,t,r} \in \{0,1\}, \forall u \in \mathcal{U}, \forall t \in \mathcal{T}, \forall r \in \mathcal{R}$. If $u$ is associated to $r$ at time $t$, then $z^{RU}_{u,t,r} = 1$, and if not, $z^{RU}_{u,t,r}=0$.

A given data center, $j \in \mathcal{J}$, can be located either in the edge cloud, $\mathcal{J_E}$, or in the regional cloud, $\mathcal{J_R}$. A data center in the edge cloud, $j_E \in \mathcal{J_E}$, is located at position $P_{j_E} \in \{p \in \mathbb{R}^2: L_1 \leq \| p \| \leq L_2\}$. Similarly, a data center in the regional cloud, $j_R \in \mathcal{J_R}$, is located at position $P_{j_R} \in \{p \in \mathbb{R}^2: L_3 \leq \| p \| \leq L_4\}$. A data center can provide the function of a \gls{du}, \gls{cu} or both. The \gls{du} functions are only implemented in the edge cloud. The \gls{cu} function can be implemented in the edge cloud or in the regional cloud. Each \gls{ru} is fully connected to the edge cloud data centers.

There are also the datacenters located at the core cloud site, $\mathcal{J_N}$, which host the initial positions of the \gls{upf} and are located at position $P_{j_N} \in \{p \in \mathbb{R}^2: L_{cn1} \leq \| p \| \leq L_{cn2}\}$, such that $\mathcal{J} = \mathcal{J_E} \cup \mathcal{J_R} \cup \mathcal{J_N}$. The \gls{upf} may later be re-allocated in the decoupled-\gls{upf} model to any other datacenter in $\mathcal{J}$.

When a \gls{ue} requests a communication to a \gls{ru}, it will be provided a slice $s \in \mathcal{S}$, and it will be associated to a \gls{du} in the edge cloud. Also, it will be associated to a \gls{cu} that can be on edge cloud or regional cloud depending on the network usage as well as user requirements. The slice $s$ has a required data rate of $\lambda_s$ and a maximum modeled latency $L_{max}$.

The number of \glspl{prb} that a \gls{ue} needs from a candidate \gls{ru} follows the 3GPP physical layer procedures \cite{3gppTS38214r19}. A flat-fading channel is assumed across the bandwidth allocated to a \gls{ue}, so a single \gls{sinr} value applies to all of its \glspl{prb}, and the spectral efficiency is given by the Shannon capacity

\begin{equation}
    \label{eq:spectralefficiency}
    SE = \log_2(1 + SINR) = \log_2\left(1 + \frac{P_{rx}}{I + N}\right),
\end{equation}
where $P_{rx}$ is the received power, $I$ the interference, and $N$ the noise. The received power is $P_{rx} = P_{tx} - PL$ (in dBm), where $P_{tx}$ is the \gls{ru} transmit power per \gls{mimo} layer and $PL$ is the path loss of the TR~38.901 Urban Microcell (UMi) Street Canyon model \cite{3gppTR38901r19}, including the \gls{los} probability, \gls{los} and non-\gls{los} path loss with effective environment height $h_E = 1$~m, and log-normal shadowing with standard deviation 4~dB (\gls{los}) or 7.82~dB (non-\gls{los}). Shadowing and \gls{los} state evolve along each trajectory as first-order autoregressive processes in the distance travelled, with correlation distances of 10/13~m (\gls{los}/non-\gls{los} shadowing) and 50~m (\gls{los} state). The noise power is $N = 10\log_{10}(k_B T B/1~\text{mW}) + 9$~dB, where $k_B$ is the Boltzmann constant, $T = 300$~K, $B = 20$~MHz, and 9~dB is the \gls{ue} noise figure \cite{3gppTR38901r19}. The interference is the sum of the powers received from all non-serving \glspl{ru}, which are assumed to transmit on all \glspl{prb} (full-load reuse-1), a conservative assumption. The spectral efficiency selects the modulation order $Q_m$ and code rate $R$ of the highest \gls{mcs} whose spectral efficiency is below it; the \gls{urllc} slice uses the low-spectral-efficiency \gls{mcs} table, Table 5.1.3.1-3 of \cite{3gppTS38214r19}. Together with the number of layers, $Q_m$, and $R$ determine the transport block size $TBS_{u,t,r}(n)$ of an allocation of $n$ \glspl{prb}, computed as in clause 5.1.3.2 of \cite{3gppTS38214r19} with two layers and 156 resource elements per \gls{prb}. Because the transport block size is quantized per allocation, $TBS(n) \neq n \cdot TBS(1)$ in general.

The number of \glspl{rb} allocated to a \gls{ue} $u$, at a time $t$, by a given \gls{ru} $r$ is represented by the parameter $RB_{u,t,r}$. Given a required data rate $\lambda_{s(u)}$ for the slice $s$ associated to \gls{ue} $u$, the number of \glspl{rb} allocated to $u$ by $r$ is calculated with \eqref{eq:rbrequirement} as the smallest allocation whose transport block carries the slice's bits per slot, where $T_{slot}(s)$ is the slot duration for the numerology used by slice $s$, $T_{slot}(s) = 1~\text{ms}/2^{\mu}$, i.e., 0.25~ms for $\mu = 2$. The total number of \glspl{rb} allocated by \gls{ru} $r$ to all \glspl{ue} must not exceed the total number of \glspl{rb}, $RB_r$, which is given by system bandwidth and numerology according to Table 5.3.2-1 from \cite{3gppTS38101-1r19}.

\begin{equation}
    \label{eq:rbrequirement}
    RB_{u,t,r} = \min\{\, n \in \mathbb{Z}^{+} : TBS_{u,t,r}(n) \ge \lambda_{s(u)}\, T_{slot}(s) \,\}.
  \end{equation}

Calculating \glspl{prb} demanded by each \gls{ue} during \gls{milp} optimization would introduce non-linear relationships of unnecessary complexity for our proposed solutions. To avoid this while maintaining consistency with the physical layer model, we precomputed the required \glspl{prb} demanded for each \gls{ue}, time step, and candidate \gls{ru} along its trajectory. These values were then provided to the optimization models as fixed parameters.

To calculate the user plane latency, we consider the fronthaul delay between \gls{ru} and \gls{du}, midhaul delay between \gls{du} and \gls{cu} and backhaul delay between \gls{cu} and the \gls{upf}, where $d$, $c$, and $k$ denote the datacenters hosting the \gls{du}, \gls{cu} and \gls{upf} of the \gls{ue}. They are calculated as a function of the distance between the network functions and the speed of light in fiber ($v_{fiber} = 2 \times 10^8~m/s$), and are presented in \eqref{eq:fronthaullatency}, \eqref{eq:midhaullatency}, and \eqref{eq:backhaullatency}, respectively. The total user plane latency is calculated as the sum of fronthaul, midhaul, and backhaul delays. The maximum tolerated delay depends on the slice $s$ associated to the \gls{ue} $u$ and is denoted by $L_{max}$ in the optimization models.

\begin{equation}
    \label{eq:fronthaullatency}
    \mathcal{L}(r,d) = \frac{||P_r - P_{d}||}{v_{fiber}},
\end{equation}

\begin{equation}
    \label{eq:midhaullatency}
    \mathcal{L}(d,c) = \frac{||P_{d} - P_{c}||}{v_{fiber}},
\end{equation}

\begin{equation}
    \label{eq:backhaullatency}
    \mathcal{L}(c,k) = \frac{||P_{c} - P_{k}||}{v_{fiber}}.
\end{equation}

In the proposed coupled model, $k$ is the core cloud site of the selected path ($k \in \mathcal{K}_P$); in the proposed decoupled model, the \gls{upf} can be allocated in any datacenter, i.e., $k \in \mathcal{K} = \mathcal{J}$. 

We also consider the computational cost of a datacenter $j \in \mathcal{J}$, given by the sum of computational costs for \gls{du}, \gls{cu}, and \gls{upf} functions. The computational cost for the \gls{du} function for a \gls{ue} $u$ is represented by $g^{DU}_{u,t}$ and for the \gls{cu} function is represented by $g^{CU}_{u,t}$, and is given in \gls{gops}. The total computational capacity of a datacenter $j$ is represented by $C_j$. To calculate the computational cost, $g_{u,t,r}$, of \gls{ue} $u$ at $t$ when served by \gls{ru} $r$, we use \eqref{eq:computationalcost} \cite{mondalOpticalFrontMidHaul2022,hojeijFlexibleAssociationPlacement2024}, where $A$ is the number of antennas, $Q_m$ is the modulation order, $R$ is the coding rate, $v_{layers}$ is the number of \gls{mimo} layers and $RB_{u,t,r}$ is the number of \glspl{rb} demanded by \gls{ue} $u$ at  $t$ by its serving \gls{ru} $r$.

\begin{equation}
    \label{eq:computationalcost}
    g_{u,t,r} = \left(3A + A^2 + \frac{Q_m \cdot R \cdot v_{layers}}{3}\right) \, \frac{RB_{u,t,r}}{10}.
\end{equation}

From \eqref{eq:computationalcost}, we can separate the computational cost for \gls{du} and \gls{cu} functions as given in \eqref{eq:computationalcostodu} and \eqref{eq:computationalcostocu}, respectively, where $\alpha_{DU}$ and $\alpha_{CU}$ are scaling factors representing the portion of computational cost related to each function. Considering split option 7.2x or 2, 50\% of the processing is done by \gls{du} and 10\% is done by \gls{cu} \cite{mondalOpticalFrontMidHaul2022}.

\begin{subequations}
\label{eq:computationalcost_ran}

  \begin{equation}
    \label{eq:computationalcostodu}
    g_{u,t,r}^{DU} = \alpha_{DU}\, g_{u,t,r}.
  \end{equation}

  \begin{equation}
    \label{eq:computationalcostocu}
    g_{u,t,r}^{CU} = \alpha_{CU}\, g_{u,t,r}.
  \end{equation}

\end{subequations}

For the computational cost of the \gls{upf}, instead of using an equation based on \eqref{eq:computationalcost}, it will be based on throughput. In order to make it comparable to the computational cost of \gls{du} and \gls{cu} it was used \eqref{eq:computationalcostupf}, where $g^{UPF}_{u,t}$ is the computational cost for a \gls{upf} associated to user $u$, $\lambda_u$ is the throughput of user $u$, and $\beta$ is a scaling coefficient measured in GOPS/(Gb/s). To derive a value for $\beta$, it was used as a benchmark \cite{necNECsUPFMaximizes2021} that uses a 32-core CPU to achieve 320~Gb/s, and defining the processing capacity of one physical CPU core as 1~GOPS, we get that $\beta = 0.1$~GOPS/(Gb/s).

\begin{equation}
    \label{eq:computationalcostupf}
    g_{u,t}^{UPF} = \beta\, \lambda_u.
\end{equation}

This article aims to propose a model to satisfy latency requirements for \gls{urllc} users during mobility using \gls{upf} anchoring. To enable comparison of \glspl{kpi} with and without independent \gls{upf} anchoring, the following sections define two models: the coupled-\gls{upf} model, in which the \gls{upf} follows the selected end-to-end path, and the decoupled-\gls{upf} model, in which the \gls{upf} site is selected independently of the \gls{ran} chain.

\subsection{MILP: COUPLED-UPF MODEL}
\label{sec:milp-static}

The following subsections are dedicated to explain the objective function and constraints of the model. Table~\ref{tab:setsparameters} contains the summaries of sets and parameters, and variables used in the model.

\rowcolors{2}{gray!35}{white}
\begin{table*}
    \setlength{\extrarowheight}{2.5pt}
    \centering
    \caption{Descriptions of sets, parameters, and variables}
    \label{tab:setsparameters}
    \begin{tabularx}{\textwidth}{lX}
        \toprule
        \textbf{Notation}                     & \textbf{Description} \\
        \midrule
        $\mathcal{U}$ & Set of \glspl{ue}, indexed by $u$. \\
        $\mathcal{T}$, $\hat{\mathcal{T}}$ & Sets of discrete time steps, and transition time steps, $\mathcal{T} \setminus \{0\}$, indexed by $t$. \\
        $\mathcal{J}$ & Set of all datacenters, indexed by $j$. \\
        $\mathcal{R}, \mathcal{D}, \mathcal{C}, \mathcal{K}$ & Sets of all \glspl{ru}, \glspl{du}, \glspl{cu}, and candidate \gls{upf} hosting sites, indexed by $r, d, c, k$ respectively. $\mathcal{D}, \mathcal{C}, \mathcal{K} \subseteq \mathcal{J}$. \\
        $\mathcal{K}_P \subseteq \mathcal{K}$ & Subset of \gls{upf} hosting sites available, restricted to core cloud sites only. \\

        $\mathcal{H}$ & Set of handover tiers, $\{RU, DU, CU, UPF\}$, indexed by $\ell$. \\
        $\mathcal{M}_{\ell}$ & Components of tier $\ell$, indexed by $m$: $\mathcal{M}_{RU}=\mathcal{R}$, $\mathcal{M}_{DU}=\mathcal{D}$, $\mathcal{M}_{CU}=\mathcal{C}$ and $\mathcal{M}_{UPF}=\mathcal{K}_P$ (coupled) or $\mathcal{M}_{UPF}=\mathcal{K}$ (decoupled).\\
        
        $RB_r$ & Number of \glspl{prb} available at $r$. \\
        $RB_{u,t,r}$& Number of \glspl{prb} required by $u$ at $t$ when served by $r$. \\
        $W_{lat}$, $W_{drop}$ & Weight penalty for latency (per ms) and dropped connection, respectively. \\
        $H_{u,t}$ & \gls{ran} handover interruption time (ms) for $u$ at $t$, determined by the highest \gls{ran} tier that changes. \\
        $T_{intraDU}$, $T_{interDU}$, $T_{interCU}$ & Interruption time (ms) of a \gls{ran} handover whose highest changed tier is the \gls{ru} (intra-\gls{du}), the \gls{du} (inter-\gls{du}), or the \gls{cu} (inter-\gls{cu}), with $T_{intraDU} \le T_{interDU} \le T_{interCU}$. \\
        $T_{UPF}$, $W_{HO}^{UPF}$ & Interruption time (ms) of a \gls{upf} re-anchor, and its weight penalty $W_{HO}^{UPF} = W_{lat}\,T_{UPF}$. \\
        $g^{DU}_{u,t,r}$, $g^{CU}_{u,t,r}$, $g^{UPF}_{u,t}$ & Computational cost (in \gls{gops}) required to serve $u$ through \gls{ru} $r$ for the \gls{du}, \gls{cu} and \gls{upf} functions, respectively, at $t$. \\
        $C_j$ & Total computational capacity (in \gls{gops}) of $j$. \\

        $n_{u,t}$ & 1 if $u$ is not served (is dropped) at $t$, 0 otherwise. \\
        $z^{\ell}_{u,t,m}$ & 1 if  $u$ uses component $m$ at tier $\ell$ and at  $t$, 0 otherwise. \\
        
        $h^{\ell}_{u,t}$ & 1 if a handover of tier $\ell$ for $u$ occurs at $t$, 0 otherwise. \\
        $y^{\ell}_{u,t,m}$ & Auxiliary variable, 1 if $u$ stays on component $m$ at tier $\ell$ from $t-1$ to $t$, 0 otherwise. \\
        $h^{any}_{u,t}$, $h^{DC}_{u,t} \in [0,1]$ & Auxiliary variables, 1 if any \gls{ran} element, or the \gls{du} or \gls{cu}, respectively, of $u$ changes from $t-1$ to $t$, 0 otherwise. \\
        $L^{Total}_{u,t} \in \mathbb{R}_{\ge 0}$ & The calculated end-to-end latency for $u$ at $t$ (ms). \\
        $L_{max}$ & Maximum allowed modeled propagation latency (ms). \\

        \midrule
        \rowcolor{gray!0}
        \multicolumn{2}{c}{\textbf{Coupled model only}} \\
        \midrule
        $\mathcal{P}$ & Set of all pre-defined end-to-end paths, indexed by $p$. \\
        $\mathcal{P}_{u,t}^{\text{valid}} \subseteq \mathcal{P}$ & Subset of paths valid for  $u$ at  $t$ (i.e., meeting \gls{sinr} and Latency \gls{qos} pre-conditions). \\
        $S_{u,t,p}$ & Pre-calculated \gls{sinr} (dB) for $u$ on  $p$ at  $t$. \\
        $L_p$ & Pre-calculated total end-to-end latency (ms) for  $p$. \\
        $\phi^{\ell}(p)$ & Function mapping  $p$ to its tier $\ell$ component, $\ell \in \mathcal{H}$. \\

        $x_{u,t,p}$ & 1 if $u$ uses  $p$ at  $t$, 0 otherwise. \\ 

        \midrule
        \rowcolor{gray!0}
        \multicolumn{2}{c}{\textbf{Decoupled model only}} \\
        \midrule

        $\mathcal{RC}$ & Set of valid pre-defined \gls{ran} chains (tuples of \gls{ru} $\to$ \gls{du} $\to$ \gls{cu}), indexed by $rc$. \\
        $S_{u,t,rc}$ & Pre-calculated \gls{sinr} (dB) for $u$ using $rc$ at $t$. \\
        $L^{RAN}_{rc}$ & Latency (ms) of the $rc$ (Fronthaul + Midhaul). \\
        $L^{BH}_{c,k}$ & Backhaul latency (ms) from $c$ to $k$. \\
        $\mathcal{RC}_{u,t}^{\text{valid}} \subseteq \mathcal{RC}$ & Subset of \gls{ran} chains valid for $u$ at $t$ (i.e., meeting the \gls{sinr} pre-condition). \\
        
        $\phi^{\ell}(rc)$ & Function mapping  $rc$ to its tier $\ell$ component, $\ell \in \mathcal{H} \setminus \{UPF\}$. \\
        $\kappa(rc) \in \mathcal{K}_P$ & Default core site of $rc$. \\
        
        $x_{u,t,rc}$ & 1 if  $u$ uses  $rc$ at  $t$, 0 otherwise. \\ 
        $w_{u,t,rc,k}$ & Binary helper variable for linearizing $x_{u,t,rc} \land z^{UPF}_{u,t,k}$. \\
        \bottomrule
    \end{tabularx}
\end{table*}

\subsubsection{Objective Function}

The objective function is

\begin{equation}
  \label{eq:systemmodel1}
  \begin{aligned}
    \max_{x}\quad
    & \sum_{u \in \mathcal{U}} \sum_{t \in \mathcal{T}}
      \bigg[ \sum_{p \in \mathcal{P}} S_{u,t,p}\, x_{u,t,p}
        - W_{lat}\, L^{Total}_{u,t} \\
    & \qquad - W_{drop}\, n_{u,t} \bigg] \\
    & - \sum_{u \in \mathcal{U}} \sum_{t \in \hat{\mathcal{T}}}
      \left( W_{lat}\, H_{u,t} + W_{HO}^{UPF}\, h^{UPF}_{u,t} \right),
  \end{aligned}
\end{equation}
subject to \eqref{eq:static_path_selection}--\eqref{eq:radio_capacity_constraint}, where $L^{Total}_{u,t}$ is the end-to-end latency of the selected path calculated as

\begin{equation}
  L^{Total}_{u,t} = \sum_{p \in \mathcal{P}} L_p\, x_{u,t,p}.
\end{equation}

It maximizes the \gls{sinr}-weighted service of the \glspl{ue}, where the weight $S_{u,t,p}$ is the \gls{sinr} of \gls{ue} $u$ to path $p$ in time $t$, minus the weighted penalties for latency, handovers, and dropped connections. The \gls{sinr} enters in dB, and $W_{drop}$ is large enough that serving a \gls{ue} is always preferred to dropping it, even on a path with negative \gls{sinr} in dB.

The \gls{ran} interruption of a transition is priced by its type, that is, by the highest \gls{ran} tier that changes:

\begin{equation}
    \label{eq:ran_interruption}
    \begin{split}
    H_{u,t} ={}& T_{intraDU}\, h^{any}_{u,t} + \\
    &(T_{interDU}-T_{intraDU})\, h^{DC}_{u,t} + \\
    &(T_{interCU}-T_{interDU})\, h^{CU}_{u,t}.
    \end{split}
\end{equation}

An \gls{ru}-only change therefore costs $T_{intraDU}$, a \gls{du} change without a \gls{cu} change $T_{interDU}$, and a \gls{cu} change $T_{interCU}$, regardless of how many lower-tier elements also change. A \gls{upf} re-anchor adds $T_{UPF}$. Each weight is the interruption latency it adds, priced at $W_{lat}$ per ms. For every class, the evaluated configuration uses 50~ms, the conventional \gls{l3} handover interruption reported in \cite{gohHandoverDelayAnalysis2025,orsinoReducingHandoverInterruption2025}; the class structure allows cheaper intra-\gls{cu} mechanisms, such as \gls{ltm}, to be priced without changing the model. With \gls{ssc} mode~3 (make-before-break), the new \gls{upf} anchor is set up before the old one is released, so the interruption can approach zero \cite{3gppTS23501r19}; the main results use $T_{UPF} = 0.01$~ms, and Section~\ref{sec:analysis} varies it up to 100~ms.

\subsubsection{Path Selection Constraint}
At each time step $t$, each \gls{ue} $u$ must either be assigned to exactly one valid path or be in a dropped state; paths outside $\mathcal{P}_{u,t}^{\text{valid}}$ are never used ($x_{u,t,p}=0$). The lack of dropped state made the model infeasible in various runs, and to balance that it was added a weighted penalty to the objective function. The weight $W_{drop}$ is significantly higher than the other weights exactly to counter the effect of $n_{u,t}$.

\begin{equation}
\label{eq:static_path_selection}
\sum_{p \in \mathcal{P}_{u,t}^{\text{valid}}} x_{u,t,p} + n_{u,t} = 1, \quad \forall u,t \in \mathcal{T}.
\end{equation}

\subsubsection{Component Linking Constraints}
These constraints link the path selection variable $x_{u,t,p}$ to the component usage variables $z$. A component is active for a \gls{ue} if the chosen path uses it.

\begin{subequations}
  \begin{equation}
    \label{eq:static_link_ru}
        z^{RU}_{u,t,r}  = \sum_{p \in \mathcal{P} \mid \phi^{RU}(p) = r} x_{u,t,p},\quad \forall u, t \in \mathcal{T}, r,
  \end{equation}

  \begin{equation}
    \label{eq:static_link_du}
        z^{DU}_{u,t,d}  = \sum_{p \in \mathcal{P} \mid \phi^{DU}(p) = d} x_{u,t,p},\quad \forall u, t \in \mathcal{T}, d,
  \end{equation}

  \begin{equation}
    \label{eq:static_link_cu}
        z^{CU}_{u,t,c}  = \sum_{p \in \mathcal{P} \mid \phi^{CU}(p) = c} x_{u,t,p},\quad \forall u, t \in \mathcal{T}, c,
  \end{equation}

  \begin{equation}
    \label{eq:static_link_core}
        z^{UPF}_{u,t,k}  = \sum_{p \in \mathcal{P} \mid \phi^{UPF}(p) = k} x_{u,t,p},\quad \forall u, t \in \mathcal{T}, k \in \mathcal{K}_P.
  \end{equation}
\end{subequations}

\subsubsection{Compute Capacity Constraint}
The computational capacity of each datacenter is limited, and constraint \eqref{eq:static_capacity}  ensures that the total computational cost of all \glspl{ue} assigned to a datacenter does not exceed its capacity.

\begin{equation}
  \label{eq:static_capacity}
  \begin{aligned}
    \sum_{u \in \mathcal{U}} \big(& \sum_{p \mid \phi^{DU}(p)=j} x_{u,t,p}\, g^{DU}_{u,t,\phi^{RU}(p)} \\
    +& \sum_{p \mid \phi^{CU}(p)=j} x_{u,t,p}\, g^{CU}_{u,t,\phi^{RU}(p)} \\
    +& z^{UPF}_{u,t,j}\, g^{UPF}_{u,t} \big) \le C_j, \quad \forall j, t \in \mathcal{T},
  \end{aligned}
\end{equation}
where the sums are empty for any $j$ that does not host that function (\gls{du}, \gls{cu} and \gls{upf}, respectively).

\subsubsection{Handover Definition Constraints}
A handover is triggered ($h=1$) if a \gls{ue} is connected  at both $t-1$ and $t$ ($n_{u,t}=n_{u,t-1}=0$) but did not stay ($y=0$) on any component in that tier.  In \eqref{eq:ho_stay_1}--\eqref{eq:ho_def}, $u \in \mathcal{U}$, $\ell \in \mathcal{H}$ and $m \in \mathcal{M}_{\ell}$. A reconnection after a drop is not counted as a handover.

\begin{equation}
  \label{eq:ho_stay_1}
  y^{\ell}_{u,t,m} \le z^{\ell}_{u,t,m},\quad \forall u, t \in \hat{\mathcal{T}}, \ell, m,
\end{equation}

\begin{equation}
  \label{eq:ho_stay_2}
  y^{\ell}_{u,t,m} \le z^{\ell}_{u,t-1,m},\quad \forall u, t \in \hat{\mathcal{T}}, \ell, m,
\end{equation}

\begin{equation}
  \label{eq:ho_def}
  \begin{aligned}
    h^{\ell}_{u,t} + \sum_{m \in \mathcal{M}_{\ell}} y^{\ell}_{u,t,m} &\ge 1 - n_{u,t} - n_{u,t-1}, &\quad \forall u, t \in \hat{\mathcal{T}}, \ell,\\
    h^{\ell}_{u,t} + \sum_{m \in \mathcal{M}_{\ell}} y^{\ell}_{u,t,m} &\le 1 - n_{u,t}, &\quad \forall u, t \in \hat{\mathcal{T}}, \ell, \\
    h^{\ell}_{u,t} + \sum_{m \in \mathcal{M}_{\ell}} y^{\ell}_{u,t,m} &\le 1 - n_{u,t-1}, &\quad \forall u, t \in \hat{\mathcal{T}}, \ell.
  \end{aligned}
\end{equation}

The transition type is identified by two auxiliary variables, which \eqref{eq:ho_any} and \eqref{eq:ho_dc} make exact logical ORs of the \gls{ran} tier indicators:

\begin{subequations}
\label{eq:ho_aggregate}

  \begin{equation}
  \label{eq:ho_any}
    \begin{aligned}
      h^{any}_{u,t} &\ge h^{\ell}_{u,t},\\
      h^{any}_{u,t} &\le
          h^{RU}_{u,t}
          + h^{DU}_{u,t}
          + h^{CU}_{u,t}.
    \end{aligned}
  \end{equation}

  \begin{equation}
    \label{eq:ho_dc}
    \begin{aligned}
      h^{DC}_{u,t} &\ge h^{DU}_{u,t},\\
      h^{DC}_{u,t} &\ge h^{CU}_{u,t},\\
      h^{DC}_{u,t} &\le
          h^{DU}_{u,t}
          + h^{CU}_{u,t}.
    \end{aligned}
  \end{equation}

\end{subequations}

for all $u$, $t \in \hat{\mathcal{T}}$ and for every $\ell \in \{RU,DU,CU\}$. Because some per-tier indicators may carry no weight in \eqref{eq:ran_interruption}, the stay variables of the \gls{ran} tiers are also bounded from below, so that the  per-tier handover indicators remain exact:

\begin{equation}
\label{eq:ho_stay_3}
  \begin{aligned}
    y^{\ell}_{u,t,m}
        &\ge z^{\ell}_{u,t,m}
          + z^{\ell}_{u,t-1,m} - 1,\\
        &\quad \forall u,\;
          t \in \hat{\mathcal{T}},\;
          \ell \in \{RU,DU,CU\},\;
          m.
  \end{aligned}
\end{equation}

\subsubsection{Radio Capacity Constraint}
Equation \eqref{eq:radio_capacity_constraint} ensures that the total \gls{prb} allocated by each \gls{ru} $r$ to all associated \glspl{ue} does not exceed its maximum capacity $RB_r$.

\begin{equation}
    \label{eq:radio_capacity_constraint}
    \sum_{u \in \mathcal{U}} z^{RU}_{u,t,r}\,  RB_{u,t,r} \le RB_r, \quad \forall r, t \in \mathcal{T}.
\end{equation}



\subsection{MILP: DECOUPLED-UPF MODEL}
\label{sec:milp-dynamic}

Even though the decoupled-\gls{upf} model is very similar to the coupled model, it requires additional definitions. The main difference between the two models lies in the disaggregation of the path $p$ into \gls{ran} chain ($rc$) (\gls{ru}, \gls{du}, \gls{cu}) and \gls{upf} ($k$). This allows the \gls{upf} re-anchoring to any other datacenter to lower end-to-end latency. Therefore, this model maximizes the same objective \eqref{eq:systemmodel1}, now over $x$ and $z^{UPF}$, with \gls{ran} chains ($rc \in \mathcal{RC}$) in place of the coupled model's path ($p \in \mathcal{P}$):

\begin{equation}
  \label{eq:dynamicsystemmodel1}
  \begin{aligned}
    \max_{x, \,z^{UPF}}\quad
    & \sum_{u \in \mathcal{U}} \sum_{t \in \mathcal{T}}
      \bigg[ \sum_{rc \in \mathcal{RC}} S_{u,t,rc}\, x_{u,t,rc}
        - W_{lat}\, L^{Total}_{u,t} \\
    & \qquad - W_{drop}\, n_{u,t} \bigg] \\
    & - \sum_{u \in \mathcal{U}} \sum_{t \in \hat{\mathcal{T}}}
      \left( W_{lat}\, H_{u,t} + W_{HO}^{UPF}\, h^{UPF}_{u,t} \right),
  \end{aligned}
\end{equation}
subject to \eqref{eq:ho_stay_1}--\eqref{eq:ho_stay_3}  and \eqref{eq:dynamic_path_selection1}--\eqref{eq:dynamic_latency_limit}, where $L^{Total}_{u,t}$ is given by \eqref{eq:dynamiclatency}. As in the coupled model, $x_{u,t,rc}$ is defined only for chains that meet the \gls{sinr} pre-condition; the latency limit is enforced by \eqref{eq:dynamic_latency_limit}.

\subsubsection{Path Selection Constraint}
The \gls{ue} must select exactly one \gls{ran} chain and exactly one \gls{upf} site, otherwise drops the connection. As in the coupled model, a chain can be selected only if it meets the \gls{sinr} pre-condition for $u$ at $t$: $x_{u,t,rc}=0$ for $rc \notin \mathcal{RC}_{u,t}^{\text{valid}}$.

\begin{equation}
\label{eq:dynamic_path_selection1}
\sum_{rc \in \mathcal{RC}} x_{u,t,rc} + n_{u,t} = 1, \quad \forall u, t,
\end{equation}

\begin{equation}
\label{eq:dynamic_path_selection2}
\sum_{k \in \mathcal{K}} z^{UPF}_{u,t,k} + n_{u,t} = 1, \quad \forall u, t.
\end{equation}

At the first time step, a connected \gls{ue} is anchored at the default core site of its \gls{ran} chain; afterwards, any datacenter in $\mathcal{K}$ is an eligible anchor:
\begin{equation}
  \label{eq:dynamic_default_core}
  z^{UPF}_{u,0,\kappa(rc)} \ge x_{u,0,rc}, \quad \forall u, rc \in \mathcal{RC}.
\end{equation}

\subsubsection{Component Linking and Capacity Constraints}
The selected \gls{ran} chain determines the active \gls{ru}, \gls{du}, and \gls{cu}, whereas the \gls{upf} anchor variable determines the active \gls{upf} site.

\begin{equation}
    \label{eq:dynamic_link_ru}
    z^{RU}_{u,t,r}  = \sum_{rc \in \mathcal{RC} \mid \phi^{RU}(rc) = r} x_{u,t,rc},\quad \forall u, t \in \mathcal{T}, r,
\end{equation}

\begin{equation}
    \label{eq:dynamic_link_du}
    z^{DU}_{u,t,d}  = \sum_{rc \in \mathcal{RC} \mid \phi^{DU}(rc) = d} x_{u,t,rc},\quad \forall u, t \in \mathcal{T}, d,
\end{equation}

\begin{equation}
    \label{eq:dynamic_link_cu}
    z^{CU}_{u,t,c}  = \sum_{rc \in \mathcal{RC} \mid \phi^{CU}(rc) = c} x_{u,t,rc},\quad \forall u, t \in \mathcal{T}, c,
\end{equation}

\begin{equation}
  \label{eq:dynamic_capacity}
  \begin{aligned}
      \sum_{u \in \mathcal{U}} \big(& \sum_{rc \mid \phi^{DU}(rc)=j} x_{u,t,rc}\, g^{DU}_{u,t,\phi^{RU}(rc)} \\
    +& \sum_{rc \mid \phi^{CU}(rc)=j} x_{u,t,rc}\, g^{CU}_{u,t,\phi^{RU}(rc)} \\
    +& z^{UPF}_{u,t,j}\, g^{UPF}_{u,t} \big) \le C_j, \quad \forall j, t \in \mathcal{T},
  \end{aligned}
\end{equation}
where, as in \eqref{eq:static_capacity}, variables are zero at datacenters not hosting the function.

\begin{equation}
    \label{eq:dynamic_radio_capacity}
    \sum_{u \in \mathcal{U}} z^{RU}_{u,t,r}\,  RB_{u,t,r} \le RB_r, \quad \forall r, t \in \mathcal{T}.
\end{equation}

\subsubsection{Linearization}
Equations \eqref{eq:linearization} and \eqref{eq:linearization4} are used to linearize  $w_{u,t,rc,k} = x_{u,t,rc}\,  z^{UPF}_{u,t,k}$ \cite{williamsModelBuildingMathematical}.

\begin{equation}
  \label{eq:linearization}
  \begin{aligned}
    w_{u,t,rc,k}
    &\le x_{u,t,rc},
    \\
    w_{u,t,rc,k}
    &\le z_{u,t,k}^{UPF},
    \\
    w_{u,t,rc,k}
    &\ge x_{u,t,rc}
        +z_{u,t,k}^{UPF}-1, \forall u,t,rc,k.
  \end{aligned}
\end{equation}

\begin{equation}
      \label{eq:linearization4}
      \sum_{rc \in \mathcal{RC}} \sum_{k \in \mathcal{K}} w_{u,t,rc,k} = 1 - n_{u,t},\quad \forall u, t \in \mathcal{T}.
\end{equation}

\subsubsection{Latency Calculation}
The total latency is the sum of the fixed RAN latency and the variable Backhaul latency, calculated only for the active path combination $w$.

\begin{equation}
    \label{eq:dynamiclatency}
L^{Total}_{u,t} = \sum_{rc \in \mathcal{RC}} \sum_{k \in \mathcal{K}} w_{u,t,rc,k}\, \left( L^{RAN}_{rc} + L^{BH}_{\phi^{CU}(rc), k} \right),
\end{equation}

\begin{equation}
    \label{eq:dynamic_latency_limit}
    L^{Total}_{u,t} \le L_{max}\,(1 - n_{u,t}), \quad \forall u, t \in \mathcal{T}.
\end{equation}

\subsection{COMPLEXITY ANALYSIS}
\label{sec:complexity}

 Let $U$, $T$, $P$, $Q$, $R$, $D$, $C$, $J$ denote the numbers of \glspl{ue}, time steps, pre-defined end-to-end paths, valid \gls{ran} chains, \glspl{ru}, \glspl{du}, \glspl{cu}, and datacenters, respectively. $K_P$ is the number of core sites used by the coupled model's paths and $K$ the number of candidate \gls{upf} sites of the decoupled model. For readability, $N_P = R+D+C+K_P$ and $N = R+D+C+K$.

\subsubsection{Formulation Size}
\label{sec:formulation_size}
Table~\ref{tab:complexity_size} shows the number of binary variables and constraints in the coupled and decoupled models as defined in Sections~\ref{sec:milp-static} and \ref{sec:milp-dynamic}.

\rowcolors{2}{gray!35}{white}
\begin{table*}
    \setlength{\extrarowheight}{2.5pt}
    \centering
    \caption{Number of variables and constraints per constraint block}
    \label{tab:complexity_size}
    \begin{tabular}{lccc}
        \toprule
        \textbf{Block} & \textbf{Binary Variables} & \textbf{Continuous Variables} &\textbf{Constraints} \\
        \midrule
        \rowcolor{gray!0}
        \multicolumn{4}{c}{\textbf{Coupled model}} \\
        \midrule
        Selection \eqref{eq:static_path_selection} & $UT(P+1)$ && $UT$ \\
        Linking \eqref{eq:static_link_ru}--\eqref{eq:static_link_core} & $UTN_P$ & &$UTN_P$ \\
        Handover \eqref{eq:ho_stay_1}--\eqref{eq:ho_stay_3} & $U(T-1)(N_P+4)$ &  $2U(T-1)$ & $U(T-1)(2N_P+R+D+C+19)$ \\
        Capacity \eqref{eq:static_capacity}, \eqref{eq:radio_capacity_constraint} & -- && $T(J+R)$ \\
        \midrule
        \textbf{Total} & 
        $\begin{gathered}
          UT(P+N_P+1)  + \\
          +U(T-1)(N_P+4)
        \end{gathered}$ & 
        $2U(T-1)$ 
        &
        $\begin{gathered}
          UT(N_P+1)  + \\
          +U(T-1)(2N_P+R+D+C+19)+ \\
          + T(J+R)
        \end{gathered}$ \\
        \midrule
        \rowcolor{gray!0}
        \multicolumn{4}{c}{\textbf{Decoupled model}} \\
        \midrule
        Selection \eqref{eq:dynamic_path_selection1}--\eqref{eq:dynamic_default_core} & $UT(Q+K+1)$ && $2UT+UQ$ \\
        Linking \eqref{eq:dynamic_link_ru}--\eqref{eq:dynamic_link_cu} & $UT(R+D+C)$ && $UT(R+D+C)$ \\
        Handover \eqref{eq:ho_stay_1}--\eqref{eq:ho_stay_3} & $U(T-1)(N+4)$ &  $2U(T-1)$ & $U(T-1)(2N+R+D+C+19)$ \\
        Capacity \eqref{eq:dynamic_capacity}, \eqref{eq:dynamic_radio_capacity} & -- && $T(J+R)$ \\
        Linearization \eqref{eq:linearization}, \eqref{eq:linearization4} & $UTQK$ && $3UTQK+UT$ \\
        Latency \eqref{eq:dynamiclatency}, \eqref{eq:dynamic_latency_limit} & &  $UT$& $2UT$ \\
        \midrule
        \textbf{Total} & 
        $\begin{gathered}
          UT(Q+QK+N+1)+ \\
          +U(T-1)(N+4)
        \end{gathered}$ &
        $2U(T-1)+UT$ &
        $\begin{gathered}
          3UTQK  + UT(R+D+C+5) + \\
          + U(T-1)(2N+R+D+C+19) + \\
          + UQ + T(J+R)
        \end{gathered}$ \\
        \bottomrule
    \end{tabular}
\end{table*}

For the coupled model, the binary variables count is $\mathcal{O}(UT(P+R+D+C+K_P))$ and the constraints count is $\mathcal{O}(UT(R+D+C+K_P)+T(J+R))$. For the decoupled model, the binary variables count is $\mathcal{O}(UTQK)$ and the constraints count is $\mathcal{O}(UTQK)$. Since each path of the coupled model pairs a \gls{ran} chain with one of the $K_P$ core sites, $P \le QK_P \le QK$; as also $N_P \le N$, the decoupled model is at least as large as the coupled one. The difference comes from the linearization, which pairs every \gls{ran} chain with all $K$ candidate \gls{upf} sites rather than only the $K_P$ core sites used by the coupled model's paths.

\subsubsection{Computational Complexity}

Our models can be seen as a combination of several problems from communication networks, e.g., \gls{ue}--\gls{ru} assignment, virtual network function placement, and \gls{ue} mobility management. We analyze the computational complexity from the \gls{ue}--\gls{ru} assignment perspective, since it is present in both the coupled and decoupled models, and a restricted case of it is equivalent to the 3-PARTITION problem, which is NP-complete in the strong sense \cite{gareyComputersIntractabilityGuide1979}.

In \cite{gareyComputersIntractabilityGuide1979}, an instance of 3-PARTITION consists of a finite set $A$ of $3m$ elements, a bound $B \in \mathbb{Z}^+$, and a size $s(a) \in \mathbb{Z}^+$ for each $a \in A$, such that $s(a)$ satisfies $B/4 < s(a) < B/2$, and $\sum_{a \in A}{s(a)}=mB$. The question is whether $A$ can be partitioned into $m$ disjoint sets $\{S_1, S_2, \ldots , S_m\}$ such that $\sum_{a \in S_i}{s(a)}=B$, for each $1 \le i \le m$.

\begin{definition}[\gls{ue}--\gls{ru} Assignment]\label{def:ue-ru}
An instance of this problem consists of a set of \glspl{ue} $\mathcal{U}$, a set of \glspl{ru} $\mathcal{R}$, a \gls{prb} budget  $RB_r \in \mathbb{Z}^+$ for each $r \in \mathcal{R}$, and a demand $RB_{u,t,r}  \in \mathbb{Z}^+$ for each $u \in \mathcal{U}$ when served by \gls{ru} $r$ at time step $t \in \mathcal{T}$. The question is whether there exist $z^{RU}_{u,t,r} \in \{0,1\}$, with $\sum_{r \in \mathcal{R}} z^{RU}_{u,t,r} = 1$ for each $u \in \mathcal{U}$, such that $\sum_{u \in \mathcal{U}}{z^{RU}_{u,t,r}\,  RB_{u,t,r}} \le RB_r$ for each $r \in \mathcal{R}$.
\end{definition}

\begin{theorem}\label{thm:np-hard}
The \gls{ue}--\gls{ru} assignment problem in Definition~\ref{def:ue-ru} is NP-complete in the strong sense. Consequently, the coupled and decoupled models are NP-hard.
\end{theorem}

\begin{IEEEproof}
Given an arbitrary instance of 3-PARTITION with set $A = \{a_1, a_2, \ldots, a_{3m}\}$, bound $B$, and sizes $s(a)$, we construct an instance of the problem in Definition~\ref{def:ue-ru} as follows. Consider a single time step ($\mathcal{T}=\{0\}$), a set of \glspl{ru} $\mathcal{R} = \{r_1, r_2, \ldots, r_m\}$, each with a \gls{prb} budget $RB_r = B$, and a set of \glspl{ue} $\mathcal{U} = \{u_1, u_2, \ldots, u_{3m}\}$, where each \gls{ue} $u_i$ demands $RB_{u_i,0,r} = s(a_i)$ \glspl{prb} from any \gls{ru} $r \in \mathcal{R}$. Also consider that each \gls{ru} belongs to exactly one valid end-to-end path $p_j$ (or \gls{ran} chain, in the decoupled model), that there is a single core site, and that each datacenter has sufficient capacity such that its capacity constraint is non-binding. Given that there is a single time step, $\hat{\mathcal{T}} = \varnothing$, so all handover variables are zero, and latency affects only the objective, not feasibility. We show that this instance has a zero-drop solution if and only if the 3-PARTITION instance is a yes-instance.

First, suppose the 3-PARTITION instance is a yes-instance, with partition $S_1, S_2, \ldots, S_m$ of $A$. Assign each \gls{ue} $u_j$ to a \gls{ru} $r_i$ if and only if $a_j \in S_i$, i.e., $z^{RU}_{u_j,0,r_i}=1$. Since the sets $S_i$ are disjoint and cover $A$, every \gls{ue} is assigned to exactly one \gls{ru}. The load of each \gls{ru} $r_i$ is $\sum_{u \in \mathcal{U}}{z^{RU}_{u,0,r_i}\,  RB_{u,0,r_i}} = \sum_{a_j \in S_i}{s(a_j)} = B = RB_{r_i}$. Then, every \gls{ru} $r_i$ has sufficient budget to supply every \gls{ue} from set $S_i$, so the assignment has no drops.

Conversely, suppose there is a zero-drop assignment. The load of each \gls{ru} is at most $RB_r = B$, and, since no \gls{ue} is dropped, the loads sum to the total demand $\sum_{a \in A} s(a) = mB$. As there are $m$ \glspl{ru}, each \gls{ru} must carry exactly $B$. Therefore, the sets $S_i = \{a_j : z^{RU}_{u_j,0,r_i}=1\}$, for $1 \le i \le m$, partition $A$ with $\sum_{a \in S_i}{s(a)}=B$ and the 3-PARTITION instance is a yes-instance.

Furthermore, the problem is in NP, since a given assignment can be verified in $\mathcal{O}(UR)$ time. The construction creates $m$ \glspl{ru}, $3m$ \glspl{ue}, and $3m^2$ \gls{prb} demands, all copied from the 3-PARTITION instance without modification, and thus takes $\mathcal{O}(m^2)$ time. Hence, the problem in Definition~\ref{def:ue-ru} is NP-complete in the strong sense.

Finally, if every path offers the same \gls{sinr} and latency in this instance, the objective of both models decreases with each dropped \gls{ue}, so their optimum has zero drops if and only if a zero-drop assignment exists; hence both models are NP-hard.
\end{IEEEproof}

\subsection{GREEDY BASELINES}
\label{sec:greedy}

We developed two greedy mobility policies to serve as radio-aware but capacity-unaware reference baselines: \textit{i.} the first one, which we call the instantaneous policy (Algorithm~\ref{alg:instantaneous-greedy}), connects each UE to the \gls{ru} that provides the highest \gls{sinr} value; \textit{ii.} the other policy, which we call A3-inspired (Algorithm~\ref{alg:a3-inspired-greedy}), selects a new \gls{ru} only if its \gls{sinr} exceeds that of the current serving \gls{ru} by a configured hysteresis margin for a configured time-to-trigger duration.

Because these policies do not consider capacity constraints during selection, one or more time steps in a given scenario may be infeasible. For example, the aggregate \gls{prb} demand of the \glspl{ue} assigned to a \gls{ru} may exceed its available \gls{prb} capacity. Computational-capacity constraints at the datacenters may also be violated, thereby also contributing to infeasibility.

The instantaneous policy is expected to produce more handovers and ping-pong events than the A3-inspired policy. That is because even the smallest fluctuation in \gls{sinr} that changes which \gls{ru} is the best candidate is enough to trigger a handover under the instantaneous policy. Meanwhile, the A3-inspired policy, which compares \gls{sinr} (one of the quantities TS 38.331 \cite{3gppTS38331r19} allows for event A3), applies a 3~dB hysteresis margin and a two-step (1~s) time-to-trigger, which may keep a \gls{ue} on its serving \gls{ru} for longer.

Both policies are applied to the coupled and decoupled placement models. In the coupled model, the decision is made to select an end-to-end path, and the core site remains coupled to that path. In the decoupled model, the policy first selects the \gls{ran} chain according to the radio rule and then selects the core site with the lowest modeled end-to-end latency.

\begin{figure}[t]
    \refstepcounter{algorithm}

    \hrule
    \vspace{3pt}
    \noindent\textbf{Algorithm \thealgorithm: Instantaneous greedy policy}
    \label{alg:instantaneous-greedy}
    \vspace{3pt}
    \hrule
    \vspace{4pt}

    \begin{algorithmic}[1]
    \FOR{each UE}
      \FOR{each time step}
        \STATE Calculate the SINR for each candidate RU
        \IF{placement model is coupled}
          \STATE Select the end-to-end path with the highest SINR
        \ELSE
          \STATE Select the RAN chain with the highest SINR
          \STATE Select the core site with the lowest modeled end-to-end latency
        \ENDIF
      \ENDFOR
    \ENDFOR
  \end{algorithmic}

    \vspace{2pt}
    \hrule
 \end{figure}

 \begin{figure}[t]
    \refstepcounter{algorithm}

    \hrule
    \vspace{3pt}
    \noindent\textbf{Algorithm \thealgorithm: A3-inspired policy}
    \label{alg:a3-inspired-greedy}
    \vspace{3pt}
    \hrule
    \vspace{4pt}

    \begin{algorithmic}[1]
    \IF{placement model is coupled}
      \STATE Define candidates as end-to-end paths
    \ELSE
      \STATE Define candidates as RAN chains
    \ENDIF

    \FOR{each UE}
      \STATE Initialize the serving and pending candidates
      \STATE Initialize the time-to-trigger counter

      \FOR{each time step}
        \STATE Calculate the SINR for each candidate
        \STATE Identify the candidate with the highest SINR

        \IF{there is no current serving candidate}
          \STATE Select the highest-SINR candidate
        \ELSIF{the highest-SINR candidate is the serving candidate}
          \STATE Retain the serving candidate and reset the counter
        \ELSIF{its SINR exceeds the serving SINR by the hysteresis margin}
          \IF{it is the current pending candidate}
            \STATE Increment the time-to-trigger counter
          \ELSE
            \STATE Set it as the pending candidate and reset the counter
          \ENDIF

          \IF{the time-to-trigger requirement is satisfied}
            \STATE Select the pending candidate and reset the counter
          \ELSE
            \STATE Retain the serving candidate
          \ENDIF
        \ELSE
          \STATE Retain the serving candidate and reset the counter
        \ENDIF

        \IF{placement model is decoupled}
          \STATE Select the core site with the lowest modeled end-to-end latency
        \ENDIF
      \ENDFOR
    \ENDFOR
  \end{algorithmic}

    \vspace{2pt}
    \hrule
 \end{figure}

\subsection{GENETIC ALGORITHM (GA)}
\label{sec:ga}

The \gls{ga} \cite{goldbergGeneticAlgorithmsSearch1989} is used as a heuristic for solving the assignment of each \gls{ue}, as well as \gls{upf} placement, while respecting capacity and latency constraints. The fitness function uses the same \gls{sinr}, latency, re-anchoring, handover, and drop terms as \gls{milp}'s objective function. Capacity violations receive an additional penalty during candidate evaluation and are addressed by the repair procedure. The controller's procedure is described in Algorithm~\ref{alg:ga-method}, which is better explained as follows. The \gls{ga} method is a capacity-aware and latency-aware heuristic, which searches for high-quality feasible solutions without guaranteeing optimality, allowing it to scale to cases in which exact optimization becomes impractical.

The controller operates with a one-step horizon, i.e., causally. At time step $t \in \mathcal{T}$, it uses the current ($t$) network state and previously ($t-1$) committed assignment. A gene is one \gls{ue} decision at the current step, and an allele is the value assigned to it. Because the horizon is one step, a chromosome is a vector of $|\mathcal{U}|$ alleles, one per \gls{ue}. In the coupled model, an allele selects one valid end-to-end path, and the \gls{upf} follows the selected path. In the decoupled model, an allele selects a valid \gls{ran} chain together with a \gls{upf} location.

The previously committed assignment is carried into the decision at $t$ as boundary state. This is required for the handover terms to be well defined, comparing the assignment at $t$ against the one at $t-1$. A short history of recent committed assignments is also retained so that the dwell and ping-pong repairs can recognize oscillation that spans a step boundary.

Before the evolutionary search, locally invalid paths are discarded using the configured \gls{sinr} and modeled propagation latency limits. The remaining candidate assignments are evaluated jointly across \glspl{ue}, rather than independently for each \gls{ue}. That is necessary because \gls{prb} demand and computational demands of \glspl{du}, \glspl{cu}, and \glspl{upf} are shared resources.

Local admissibility is a per-\gls{ue} property and does not imply a feasible network state. Two \glspl{ue} may each hold an admissible candidate on the same \gls{ru} while their combined \gls{prb} demand exceeds $RB_r$; the same applies to $C_j$ at the \gls{du}, \gls{cu} and \gls{upf} tiers. Capacity is therefore a coupling constraint across $\mathcal{U}$, and the \gls{ga} evaluates and repairs chromosomes jointly over all \glspl{ue} rather than optimizing each \gls{ue} independently.

The initial population is seeded with the assignment produced by the instantaneous greedy policy of Section~\ref{sec:greedy}, repaired to satisfy the shared resource capacities, together with randomized and mutated variants of it. Seeding from a radio-aware solution means the search begins in a region that already satisfies local admissibility and has only to resolve contention.

Each generation selects parents through tournament selection (size $3$), retains the two best candidates, and creates the remaining population through crossover and mutation. The evaluated controller uses single-point crossover (rate $0.8$), whereas mutation replaces selected assignments with alternatives from the corresponding candidate set. The search operators consider only connected alternatives, if at least one valid connected option exists, with a per-gene rate of $0.05$. A disconnected assignment remains available to the repair procedure when no feasible placement can be found.

Crossover and mutation are unaware of capacity, so they can produce chromosomes that are locally admissible but globally infeasible. Consequently, every generated chromosome passes through a repair procedure. First, invalid assignments are corrected. The algorithm then attempts to reconnect dropped \glspl{ue} using admissible alternatives that respect the remaining capacity. 

Capacity repair examines the aggregate \gls{ru}, \gls{du}, \gls{cu}, and \gls{upf} loads across all \glspl{ue}. When a component is overloaded, it attempts to move one of its assigned \glspl{ue} to another admissible placement. The move providing the greatest overload reduction is preferred, with radio quality and latency used to distinguish equivalent alternatives. If no reassignment reduces the overload, the least favorable affected assignment is dropped. This process continues until the resource capacities are respected.

After the search, a final time-step repair rebuilds the joint assignment and attempts one-hop displacement to reconnect remaining dropped \glspl{ue}. A temporal repair then applies two passes: a \gls{ran} hold, which reverts a change of \gls{ran} chain whenever the previous chain is still valid and fits the capacities, and, in the decoupled model, a \gls{upf} ping-pong pass, which keeps the current \gls{upf} site when the newly selected one was used within the last eight steps.

The search at each step stops on whichever of three conditions occurs first: a maximum number of generations, a patience criterion counting generations without improvement, or an optional wall-clock budget (currently, not used).

Other parameter values used in this algorithm can be checked in Table~\ref{tab:ga_optuna_search_space}.

\begin{figure}[t]
    \refstepcounter{algorithm}

    \hrule
    \vspace{3pt}
    \noindent\textbf{Algorithm \thealgorithm: \gls{ga} controller}
    \label{alg:ga-method}
    \vspace{3pt}
    \hrule
    \vspace{4pt}

    \begin{algorithmic}[1]
    \FOR{each \gls{ue}}
      \IF{placement model is coupled}
        \STATE Enumerate admissible end-to-end paths as candidates
      \ELSE
        \STATE Enumerate admissible RAN chain and UPF site pairs as candidates
      \ENDIF
    \ENDFOR
    \STATE Build a greedy seed chromosome and repair it
    \STATE Initialize the population with the seed, mutated variants, and random chromosomes
    \STATE Evaluate every chromosome
    \WHILE{generation limit, patience or time budget all unmet}
      \STATE Copy the elite chromosomes to the next generation
      \WHILE{the next generation is not full}
        \STATE Select two parents by tournament
        \STATE Apply crossover and mutation to produce an offspring
        \STATE Repair the offspring: validity, drop, capacity
        \STATE Add the offspring to the next generation
      \ENDWHILE
      \STATE Evaluate the new generation and update the incumbent
    \ENDWHILE
    \STATE Apply final time step rebuilding and one-hop displacement
    \STATE Apply the temporal repair: the \gls{ran} hold and, in the decoupled model, the \gls{upf} ping-pong pass
    \STATE \textbf{commit} the repaired chromosome as the assignment for $t$
    \STATE Store the committed assignment as boundary history for $t+1$
    \STATE \textbf{return} the committed assignment for step $t$
  \end{algorithmic}

    \vspace{2pt}
    \hrule
 \end{figure}

\section{SIMULATION AND RESULTS ANALYSIS}
\label{sec:results}

To evaluate the performance of our proposed models, we developed a comprehensive simulation environment based on Pyomo \cite{hartPyomoModelingSolving2011} and the HiGHS solver \cite{huangfuParallelizingDualRevised2018}. The objective of this experiment is to perform a direct, comparative analysis between two models: coupled \gls{upf} anchoring and decoupled \gls{upf} anchoring. The first selects one of the pre-defined \gls{ru}-\gls{du}-\gls{cu}-\gls{upf} paths,  so the \gls{upf} follows the \gls{ran} chain; whereas the decoupled model selects the \gls{ran} chain and the \gls{upf} separately, allowing the \gls{upf} to be dynamically re-anchored to any available datacenter to reduce latency. Both models were executed against an identical set of pre-generated scenarios to allow comparison. All scenarios share the \gls{ru} and datacenter positions and differ in the \gls{ue} trajectories. In each scenario the \glspl{ue} start at uniformly random positions in the cell site and move at 10~m/s (36~km/h): at every step the heading changes by a uniform random angle in $[-0.1, 0.1]$~rad, and a \gls{ue} reaching the border is reflected. This follows the outdoor random-direction, fixed-speed mobility of the TR~38.901 UMi spatial-consistency calibration \cite{3gppTR38901r19}, and lies between the 30 and 60~km/h used in the 3GPP \gls{urllc} evaluations \cite{3gppTR388242019}. Every \gls{ue} carries the TS~22.104 mobile-robot video-operated remote-control service (\gls{ue} speed up to 50~km/h; 18.75~kB every 30~ms) \cite{3gppTS22104r19}, i.e., 5~Mb/s with $L_{max} = 30$~ms, on the \gls{urllc} slice with numerology $\mu=2$. For each \gls{ue}, time step, and candidate \gls{ru}, the calculated \gls{sinr} was mapped to a \gls{mcs} according to Table~5.1.3.1-3 of \cite{3gppTS38214r19}, determining the modulation order $Q_m$, code rate $R$, and candidate-specific radio-resource demand stored in the input trace. The main simulated scenario had four \glspl{ru} that were placed on the cell site, which comprises a square area of 1~km $\times$ 1~km, each residing in the center of one quadrant. We also evaluate a layout with 16~\glspl{ru} and one with 25~\glspl{ru} in the same area. Each \gls{ru} had 3.5~GHz frequency, 4~antennas, 2~\gls{mimo} layers, 20~MHz bandwidth, and transmitting power of 44~dBm. The cloud site consisted of three annuli regions being edge (radii 5~km and 10~km, quantity 6), regional (radii 30~km and 40~km, quantity 3) and core cloud site (radii 70~km and 90~km, quantity 2). Each datacenter residing in edge cloud, regional cloud, or core network cloud has computational capacity of 350~\gls{gops}, 1,000~\gls{gops} and 2,000~\gls{gops}, respectively. Other parameter values are summarized in Table~\ref{tab:modelsimulationparameters}. Candidate paths follow the TS~38.401 relations \cite{3gppTS38401r19}: each \gls{ru} uses the edge site in its sector as \gls{du} and the regional site nearest that \gls{du} as \gls{cu}, so each \gls{ru} has a single \gls{ran} chain, and the \gls{du} and \gls{cu} of a \gls{ue} follow from its \gls{ru}. This gives 5, 28, and 44 candidate paths in the 4-, 16-, and 25-\gls{ru} layouts. The coupled model anchors the \gls{upf} at the core site of the selected path; the decoupled model may anchor it at any of the datacenters, including the regional site that hosts the \gls{cu}.

\rowcolors{2}{gray!35}{white}
\begin{table}
    \setlength{\extrarowheight}{2.5pt}
    \centering
    \caption{Model's simulation parameters}
    \label{tab:modelsimulationparameters}
    \begin{tabularx}{\columnwidth}{p{4cm}X}
        \toprule
        \textbf{Parameter}                              & \textbf{Value} \\
        \midrule
        Number of iterations & 20 \\
        Number of \glspl{ue} (baseline scenario) & [2, 5, 10, 15, 20] \\
        Scenario duration (s) & 30 \\
        Time step (s) & 0.5 \\
        \gls{ga} seeds & {1, 2, 3} \\
        Time limits (\gls{milp}) & 1800 s per run (offline), 60 s per window (causal) \\
        $RB_r$ (\glspl{prb} per \gls{ru}) & 24 \\
        $W_{lat}$, $W_{drop}$ & 0.1; 1,000 \\
        $T_{intraDU}$, $T_{interDU}$, $T_{interCU}$ (ms) & 50, 50, 50 \\
        $T_{UPF}$ (ms); $W_{HO}^{UPF}$ & 0.01; 0.001 \\
        $L_{max}$ (ms) &  30 \\
        $\gls{sinr}_{min}$ (dB) & -13.82 (as calculated from \cite{3gppTS38214r19}) \\
        CPU & a single Ryzen 7 8745HS; runs executed sequentially. \\
        \bottomrule
    \end{tabularx}
\end{table}

We ran the baseline scenario using five methods: offline \gls{milp}, causal \gls{milp}, greedy instant, greedy A3, and \gls{ga}. \gls{milp} methods use Sections~\ref{sec:milp-static}~and~\ref{sec:milp-dynamic} modelling and differ only in time horizon. Offline \gls{milp} takes all time steps and optimizes the solution for the scenario as a whole. Although it provides a full-horizon exact reference when solved to optimality, its computational cost increases with the problem size and more complex instances may reach the solver time limit. Causal \gls{milp}, on the other hand, was designed to allow the usage of \gls{milp} in a future real-time application, and uses only present and past information to provide a solution for a given time-step. Greedy instant and A3-inspired are used as defined in Section~\ref{sec:greedy}. Section~\ref{sec:ga} describes the \gls{ga} main components and design choices. It is important to note that Optuna \cite{akibaOptunaNextgenerationHyperparameter2019} was used to select the best parameter values. Used search space, as well as selected \gls{ga} controller parameters, are in Table~\ref{tab:ga_optuna_search_space}. The tuning score was the interruption time per \gls{ue}-step plus penalties for decision times above 0.5~s, for drops, and for connected steps whose effective latency exceeded $L_{max}$, computed on the decoupled model over scenarios 0--2; the best score was reached by 17 of the 60 trials: 16 sampled the selected configuration, and one differed only in a \gls{ran} hold threshold of 2 steps. Comparisons of effective latency between the controller and the \glspl{milp} therefore compare mobility policies rather than solvers.

\rowcolors{2}{gray!35}{white}
\begin{table}[t]
    \setlength{\extrarowheight}{2.5pt}
    \caption{Optuna search space and selected GA controller parameters.}
    \label{tab:ga_optuna_search_space}
    \centering
    \begin{tabularx}{\columnwidth}{p{3.0cm}X}
        \toprule
        \textbf{Hyperparameter} & \textbf{Search space}  \\
        \midrule
        Population size & $\{4,6,\mathbf{8},12,16,20,30,40\}$  \\
        Maximum generations & $\{6,\mathbf{8},12,20,40\}$  \\
        Patience & $\{\mathbf{3},5,10\}$  \\
        History window & $\{0,4,8,\mathbf{12},16\}$  \\
        \gls{ran} hold threshold & $\{1,2,\mathbf{3}\}$  \\
        \gls{upf} ping-pong window & $\{4,\mathbf{8},12\}$ \\
        \bottomrule
    \end{tabularx}

    \vspace{1mm}
    \begin{minipage}{0.98\columnwidth}
        \footnotesize
        The study used 60 trials with sampler seed 2026. Each trial evaluated the causal \gls{ga} on the decoupled model at 5, 10, and 20 \glspl{ue} over 3 scenarios and \gls{ga} seeds $\{1,2,3\}$. Selected values are bolded in the table.
    \end{minipage}
\end{table}

\begin{figure}[!tb]
    \centering
    \includegraphics[width=\columnwidth]{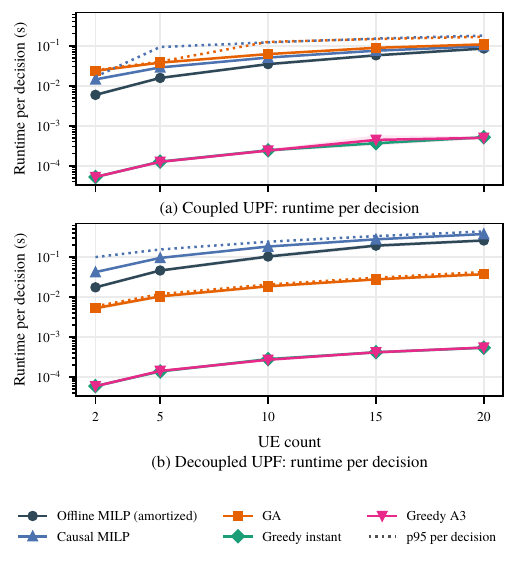}
    \caption{Runtime per decision against the number of \glspl{ue} (mean with 95\% confidence interval; dotted: 95th percentile; offline \gls{milp} amortized): (a) coupled \gls{upf}; (b) decoupled \gls{upf}.}
    \label{fig:all-methods-runtime}
\end{figure}

\begin{figure}[!tb]
    \centering
    \includegraphics[width=\columnwidth]{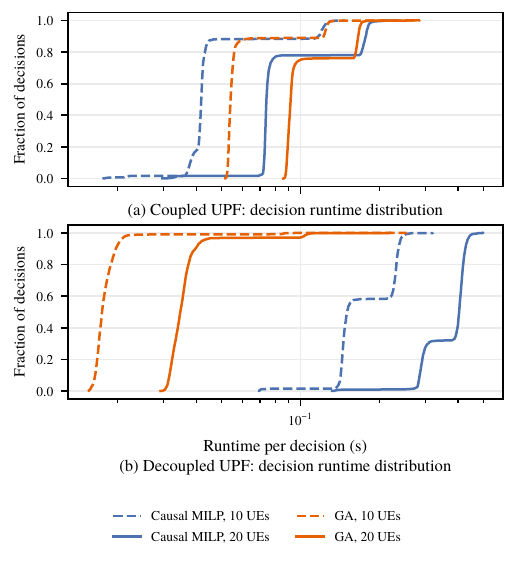}
    \caption{Empirical cumulative distribution of the runtime per decision of the causal \gls{milp} and the \gls{ga} at 10 and 20~\glspl{ue}: (a) coupled \gls{upf}; (b) decoupled \gls{upf}.}
    \label{fig:runtime-ecdf}
\end{figure}

Runtime, be it per run or per decision window, varies little across scenarios for the \gls{ga} and causal methods and \gls{ue} count, so we have chosen to represent it with line plots and the shaded band around the line is the 95\% confidence interval. Fig.~\ref{fig:all-methods-runtime} provides the information on runtime for all methods in our baseline scenario. It presents runtime for the coupled and decoupled models, from 2 to 20 \gls{ue}-counts in log-scale because greedy methods are up to two to four orders of magnitude faster than the others; the per-decision tail is shown separately in Fig.~\ref{fig:runtime-ecdf}. Every offline and causal \gls{milp} solve, including the 16-\gls{ru} runs, terminated with a proven optimum within its time limit.

\begin{figure}[!tb]
    \centering
    \includegraphics[width=\columnwidth]{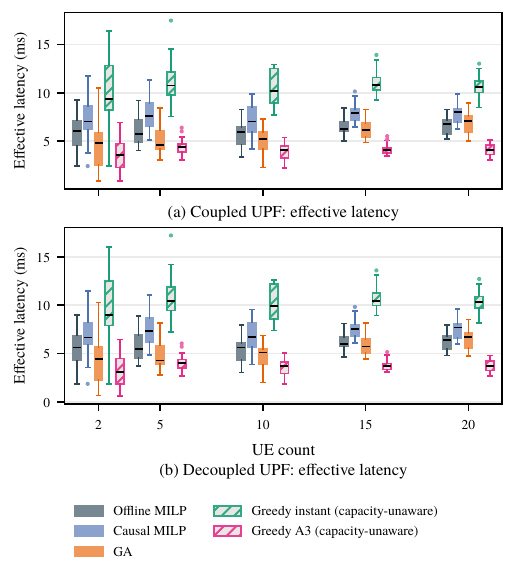}
    \caption{Scenario-level effective-latency distributions per method and number of \glspl{ue}; capacity-unaware greedy policies are hatched. (a) coupled \gls{upf}; (b) decoupled \gls{upf}.}
    \label{fig:all-methods-quality-feasibility-new}
\end{figure}

Other metrics, however, are better represented as boxplots, as is effective latency in Fig.~\ref{fig:all-methods-quality-feasibility-new}. The effective latency of a run is
\begin{equation}
  \label{eq:effective_latency}
  \bar{L}^{eff} = \frac{1}{|\mathcal{C}|} \sum_{(u,t) \in \mathcal{C}}
  \left( L^{Total}_{u,t} + H_{u,t} + T_{UPF}\, h^{UPF}_{u,t} \right),
\end{equation}
where $\mathcal{C}$ is the set of connected \gls{ue}-steps and the interruption of a transition is charged to the step in which it occurs.

\begin{figure}[!tb]
    \centering
    \includegraphics[width=\columnwidth]{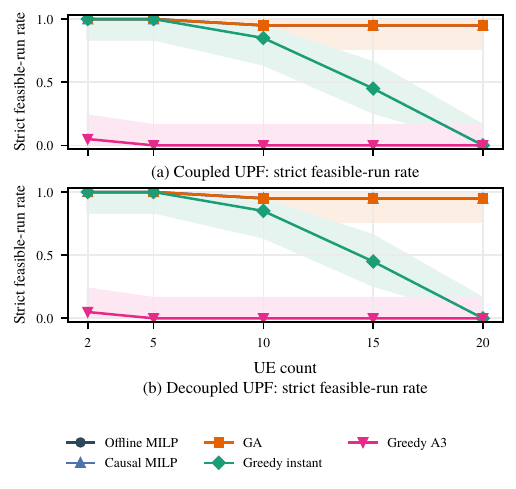}
    \caption{Strict feasible-run rate per method and number of \glspl{ue}, with 95\% confidence intervals. (a) coupled \gls{upf}; (b) decoupled \gls{upf}.}
    \label{fig:feasibility}
\end{figure}

\begin{figure}[!tb]
    \centering
    \includegraphics[width=\columnwidth]{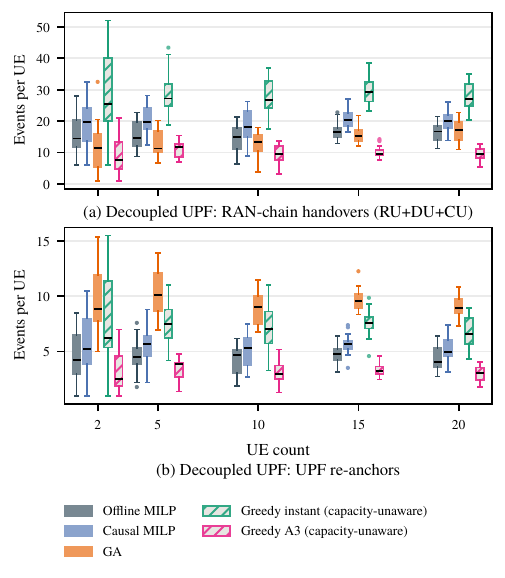}
    \caption{Scenario-level distributions of (a) \gls{ran}-chain handovers (\gls{ru}+\gls{du}+\gls{cu}), and (b) \gls{upf} re-anchors per \gls{ue} for decoupled-\gls{upf} anchoring.}
    \label{fig:all-methods-mobility-boxplots}
\end{figure}

\begin{figure}[!tb]
    \centering
    \includegraphics[width=\columnwidth]{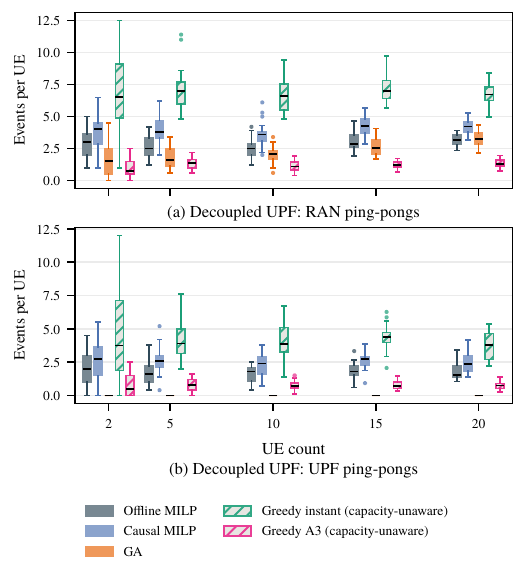}
    \caption{Scenario-level distributions of (a) \gls{ran} ping-pongs, and (b) \gls{upf} ping-pongs per \gls{ue} for decoupled-\gls{upf} anchoring.}
    \label{fig:mobility-pingpongs}
\end{figure}

Fig.~\ref{fig:feasibility} shows the strict feasible-run rate, i.e., the share of runs with no capacity violation and no dropped \gls{ue}, whether the drop is radio-forced or caused by the method; the capacity-unaware greedy baselines are often infeasible. Figs.~\ref{fig:all-methods-mobility-boxplots} and~\ref{fig:mobility-pingpongs} show mobility metrics such as \gls{ran}-chain handovers, \gls{upf} re-anchors, and \gls{ran} and \gls{upf} ping-pongs. \gls{ran}-chain handovers count changed elements (\gls{ru}, \gls{du} and \gls{cu}), so one inter-\gls{cu} transition counts three, and a ping-pong is a return to the previous chain or \gls{upf} site within four steps (2~s).

\begin{figure}[!tb]
    \centering
    \includegraphics[width=\columnwidth]{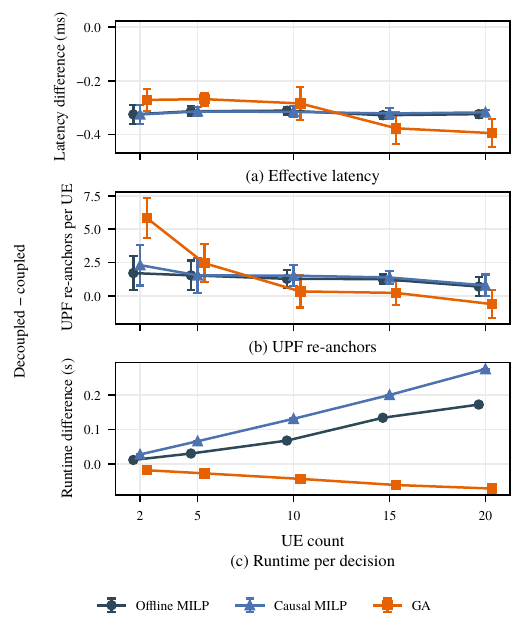}
    \caption{Paired coupled-versus-decoupled \gls{upf} anchoring effect per scenario: (a) decoupled minus coupled effective latency, (b) \gls{upf} re-anchors per \gls{ue}, and (c) runtime per decision for offline \gls{milp}, causal \gls{milp}, and \gls{ga}. Markers show the mean over scenarios and error bars the 95\% confidence interval.}
    \label{fig:static-dynamic-paired}
\end{figure}

In Fig.~\ref{fig:static-dynamic-paired} it is possible to verify the difference between paired decoupled-model results against coupled-model results. Those are shown in terms of effective latency (Fig.~\ref{fig:static-dynamic-paired} (a)), \gls{upf} re-anchors  (Fig.~\ref{fig:static-dynamic-paired} (b)), and runtime per decision (Fig.~\ref{fig:static-dynamic-paired} (c)). 

Table~\ref{tab:ga-ablation} presents the results for \gls{ga} ablation, in which the \gls{ga} components were added one at a time. What we called seed only uses a genetic algorithm population of one and zero generations, and only repairs the greedy seed. The + search row adds the \gls{ga} search as described in Section~\ref{sec:ga}, the + \gls{ran} hold row adds the \gls{ran} dwell hold and, in the decoupled model, the + \gls{upf} passes row adds the \gls{upf} ping-pong hold, which completes the full controller. The last row is the full controller without the search. The metrics shown are effective latency, \gls{ran} and \gls{upf} handovers per \gls{ue}, and runtime per decision.

\begin{figure}[!tb]
    \centering
    \includegraphics[width=\columnwidth]{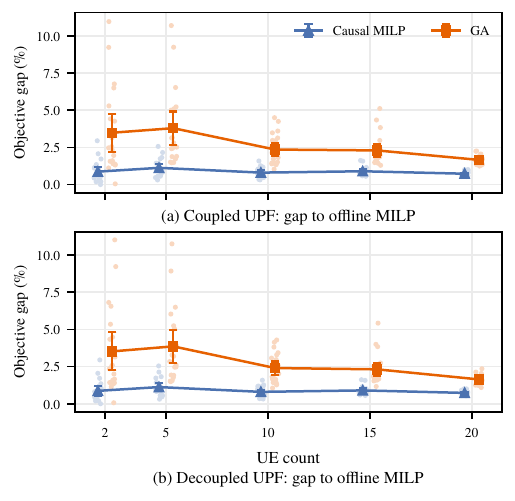}
    \caption{Objective gap of the causal \gls{milp} and the \gls{ga} to the offline \gls{milp} per scenario (markers: mean with 95\% confidence interval); (a) coupled \gls{upf}; (b) decoupled \gls{upf}.}
    \label{fig:objective-gap}
\end{figure}

Fig.~\ref{fig:objective-gap} shows objective gap between causal \gls{milp} and \gls{ga} against offline \gls{milp} for both (a) coupled and (b) decoupled models. The marker represents the mean values with 95\% confidence intervals.

\begin{figure}[!tb]
    \centering
    \includegraphics[width=\columnwidth]{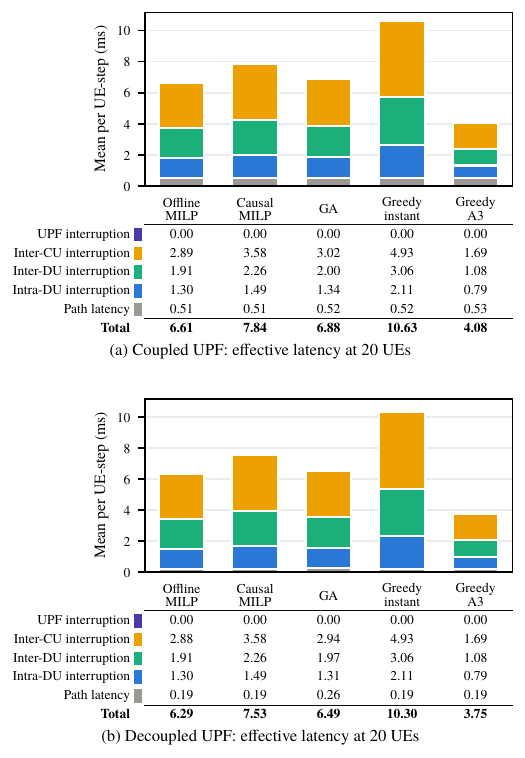}
    \caption{Mean effective latency per connected \gls{ue}-step at 20~\glspl{ue}, decomposed into path latency and the handover interruption of each tier, with the component means (ms) under each bar. (a) coupled \gls{upf}; (b) decoupled \gls{upf}.}
    \label{fig:latency-decomposition-table}
\end{figure}

With Fig.~\ref{fig:latency-decomposition-table} we show a plot of stacked bars with the different components of effective latency: \gls{upf} interruption, \gls{cu} interruption, \gls{du} interruption, \gls{ru} interruption and path latency; for both (a) coupled and (b) decoupled models. Below each plot is a table with the mean of each component and their total. We considered mean effective latency per connected \gls{ue}-step at 20 \glspl{ue}.

\begin{figure*}[!t]
    \centering
    \includegraphics[width=\textwidth]{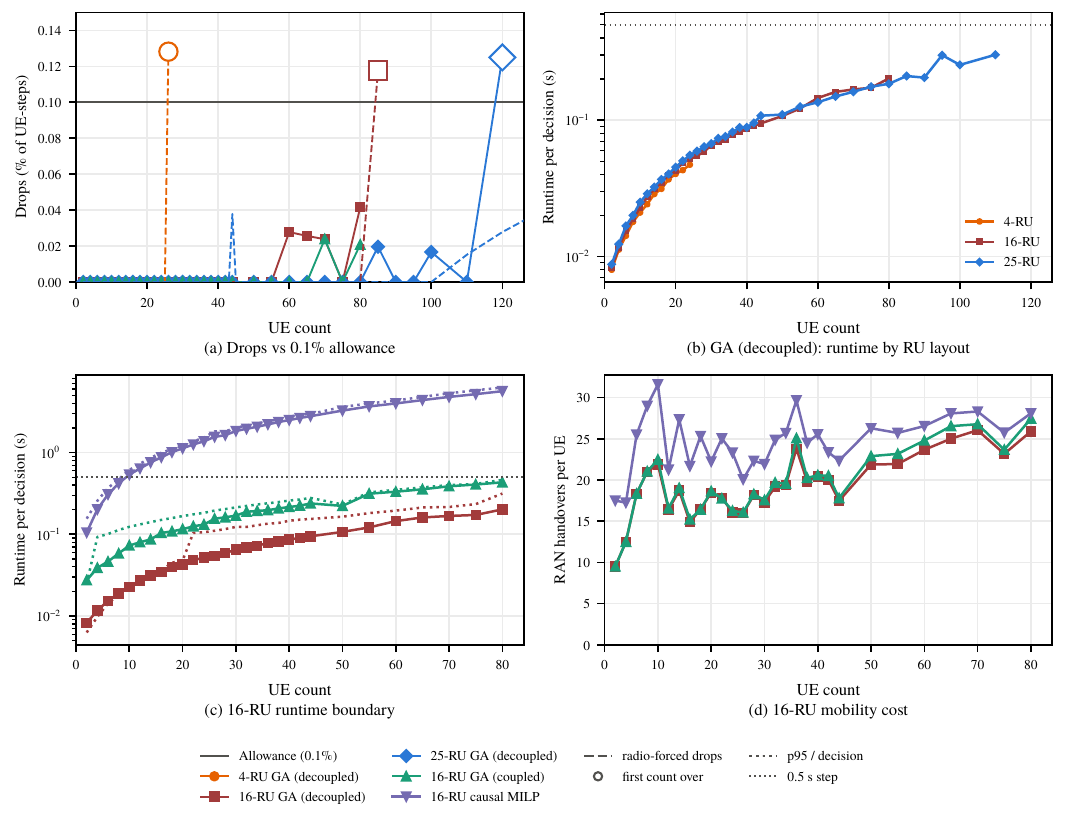}
    \caption{Provisioning frontiers under the 0.1\% allowances (24 \glspl{prb} per \gls{ru}): a \gls{ue}-count is within the frontier when both its radio-forced drops and, for every \gls{ga} seed, its method drops stay within 0.1\% of the \gls{ue}-steps. (a) worst-seed method drops (solid) and radio-forced drops (dashed) as a share of the \gls{ue}-steps, with the first failing \gls{ue}-count marked; (b) \gls{ga} (decoupled) runtime per decision for the 4-, 16-, and 25-\gls{ru} layouts up to their frontiers (24, 80, and 110~\glspl{ue}); (c) 16-\gls{ru} runtime by \gls{ue}-count for causal \gls{milp}, coupled and decoupled \gls{ga}; (d) 16-\gls{ru} number of \gls{ran} handovers per \gls{ue} by \gls{ue}-count for the same methods, up to the frontiers.}
    \label{fig:capacity-frontiers-new}
\end{figure*}

To evaluate the controller under high load, it was run on the 4-, 16-, and 25-\gls{ru} layouts with an increasing number of \glspl{ue}, one scenario per \gls{ue}-count and three \gls{ga} seeds. Since each \gls{ru} supplies a fixed budget of \glspl{prb}, drops eventually become unavoidable, so two kinds of drops are separated. Radio-forced drops are the \gls{ue}-steps that no assignment can serve under the \gls{sinr} threshold and the per-\gls{ru} \gls{prb} budgets; they are the same for every method. Method drops are the drops in excess of the radio-forced ones. The radio capacity of a layout is the largest \gls{ue}-count whose radio-forced drops do not exceed 0.1\% of the \gls{ue}-steps, and the frontier of a method is the largest \gls{ue}-count at which, in addition, its method drops stay within 0.1\% for every seed. The 16-\gls{ru} causal \gls{milp} was run on the same inputs with a 120~s window limit. Fig.~\ref{fig:capacity-frontiers-new} presents the results.

  \rowcolors{6}{gray!35}{white}
  \begin{table}[!tb]
      \centering
      \caption{\gls{ga} components added one at a time at 20~\glspl{ue}: the repaired greedy seed alone (Seed only), the \gls{ga} search from that seed, the \gls{ran} dwell hold, and the \gls{upf} passes, which  complete the full controller. In the coupled model the \gls{upf} follows the selected path, so there are no \gls{upf} passes and the full controller is the \gls{ran}-hold row. Runtime is the mean wall-clock  time per decision in deployment mode. Means over 20 scenarios and 3 \gls{ga} seeds. The last row is the full controller without the \gls{ga} search: the repaired seed followed by the \gls{ran} hold and the \gls{upf} passes.}
      \label{tab:ga-ablation}
      \footnotesize
      \setlength{\tabcolsep}{2pt}
      \begin{tabular}{lcccccccc}
          \toprule
          & \multicolumn{4}{c}{\textbf{Coupled model}} & \multicolumn{4}{c}{\textbf{Decoupled model}} \\
          \cmidrule(lr){2-5}\cmidrule(lr){6-9}
          & \textbf{Eff.\ lat.} & \textbf{RAN} & \textbf{UPF} & \textbf{Run-}
          & \textbf{Eff.\ lat.} & \textbf{RAN} & \textbf{UPF} & \textbf{Run-} \\
          & \textbf{(ms)} & \textbf{HO} & \textbf{HO} & \textbf{time}
          & \textbf{(ms)} & \textbf{HO} & \textbf{HO} & \textbf{time} \\
          \textbf{Variant} & & \textbf{(/UE)} & \textbf{(/UE)} & \textbf{(ms)}
          & & \textbf{(/UE)} & \textbf{(/UE)} & \textbf{(ms)} \\
          \midrule
           Seed only          & 10.71 & 27.9 & 7.21  & 105 & 7.97 & 20.4 & 5.86 & 29 \\
            + Search           & 8.91  & 23.0 & 10.87 & 110 & 7.59 & 20.2 & 9.95 & 36 \\
            + \gls{ran} hold   & 6.88  & 17.3 & 9.68  & 109 & 6.46 & 16.9 & 10.08 & 36 \\
            + \gls{upf} passes & \multicolumn{4}{c}{n/a}    & 6.49 & 16.9 & 9.05 & 37 \\
            Full \textminus{}~Search & 7.09 & 17.8 & 5.22 & 103 & 6.79 & 17.1 & 3.19 & 29 \\
          \bottomrule
      \end{tabular}
  \end{table}

\section{RESULTS ANALYSIS}
\label{sec:analysis}

With a near-zero re-anchoring interruption, decoupled anchoring lowered the mean effective latency for every method and load (Fig.~\ref{fig:static-dynamic-paired}). At 20~\glspl{ue} the paired reduction was $0.32 \pm 0.01$~ms for both \glspl{milp} and $0.39 \pm 0.06$~ms for the \gls{ga}, in all 20 scenarios. For the \glspl{milp} the whole reduction is path latency (0.51 to 0.19~ms): the decoupled \gls{upf} is anchored at the regional site that hosts the \gls{cu}, which removes the backhaul to the distant core sites. At this interruption the benefit therefore comes mainly from where the \gls{upf} may be anchored rather than from re-anchoring itself.

Independent anchoring matters when re-anchoring is not free. As $T_{UPF}$ grows to 10, 30, and 100~ms, the decoupled reduction at 20~\glspl{ue} grows to 0.34, 1.01 and 2.91~ms for the causal \gls{milp} and to 0.62, 1.22 and 3.12~ms for the \gls{ga}, in at least 18 of the 20 scenarios at every value: the coupled model must relocate the \gls{upf} whenever the selected path changes core site, whereas the decoupled causal \gls{milp} stops re-anchoring for $T_{UPF} \ge 10$~ms. The \gls{ga}, whose parameters were selected at $T_{UPF} = 0.01$~ms, keeps re-anchoring at high interruption (3.0 times per \gls{ue} in the decoupled model at 100~ms), and its effective latency exceeds that of the causal \gls{milp} from $T_{UPF} = 30$~ms.

In effective latency the \gls{ga} lies between the offline and the causal \gls{milp} at 20~\glspl{ue} (decoupled: 6.49 against 6.29 and 7.53~ms; coupled: 6.88 against 6.61 and 7.84~ms); paired by scenario, it is $1.04 \pm 0.15$~ms below the causal \gls{milp} (decoupled, 20 of 20 scenarios), and at 15~\glspl{ue} or fewer it is below even the offline \gls{milp}. In objective terms the order is reversed: the mean gap to the offline optimum is at most 1.1\% for the causal \gls{milp} and 1.6--3.9\% for the \gls{ga} at every load (Fig.~\ref{fig:objective-gap}). The \gls{ga}'s lower effective latency comes from its \gls{ran} hold, which keeps the serving chain unless it becomes invalid or overloaded, whereas the \glspl{milp} change \gls{ru} whenever the \gls{sinr} gain outweighs the handover price. It therefore makes fewer \gls{ran} handovers than the causal \gls{milp} (16.9 against 20.1 per \gls{ue}, decoupled) and about as many as the offline one (16.5), at the cost of more \gls{upf} re-anchors (9.05 against 5.22 and 4.40), which barely affect latency at $T_{UPF} = 0.01$~ms. At 20~\glspl{ue} all drops of every method are radio-forced. Since the 50~ms interruption exceeds $L_{max}$, every \gls{ran} handover step violates the 30~ms requirement: in the decoupled model with 20~\glspl{ue}, this is 12.4\% of the connected \gls{ue}-steps for the \gls{ga}, 14.7\% for the causal and 12.2\% for the offline \gls{milp}.

For the coupled model, the \gls{ga} has the highest runtime (6.54~s per rollout against 5.15--5.87~s for the \gls{milp} formulations). For the decoupled model it is the opposite: the \gls{ga} completed the rollout in 2.23~s, against 22.44~s for the causal and 15.51~s for the offline \gls{milp}, since the decoupled \gls{milp} chooses the \gls{ran} chain and the \gls{upf} separately and has many more variables.

The ablation in Table~\ref{tab:ga-ablation} shows where the gains of the \gls{ga} come from. The search lowers the effective latency of the repaired seed from 10.71 to 8.91~ms (coupled) and from 7.97 to 7.59~ms (decoupled), mainly by reducing \gls{ran} handovers (27.9 to 23.0 per \gls{ue} on the coupled model), whereas \gls{upf} re-anchors increase, as they are nearly free. The \gls{ran} dwell hold brings the latency to 6.88~ms (coupled) and 6.46~ms (decoupled). With a near-zero \gls{upf} interruption the \gls{upf} passes no longer lower the latency (6.49~ms), and they only reduce the re-anchors (10.08 to 9.05 per \gls{ue}). Removing only the search costs 0.20~ms on the coupled model and 0.30~ms on the decoupled model, where the seed with the stability passes runs in 29~ms per decision against 37~ms. The passes add no measurable runtime.

The radio capacity is 24, 80, and 130~\glspl{ue} for the 4-, 16-, and 25-\gls{ru} layouts. The \gls{ga} reaches it in three of the four ladders: the 4-\gls{ru} decoupled, 16-\gls{ru} coupled and 16-\gls{ru} decoupled controllers keep their method drops within the allowance up to the radio capacity, so the limit there is the radio and not the controller. The 25-\gls{ru} decoupled \gls{ga} is the exception: with 120~\glspl{ue} it exceeds the allowance (9 method drops against 7), whereas the radio-forced drops stay within it, and its frontier is 110~\glspl{ue}. At their frontiers, the mean runtime per decision is 0.05~s (4-\gls{ru}), 0.43~s (16-\gls{ru} coupled), 0.20~s (16-\gls{ru} decoupled) and 0.30~s (25-\gls{ru}). At every frontier, the mean and the 95th percentile of the decision time stay below the 0.5~s step, but up to 8 of the 180 decisions exceed it (25-\gls{ru}; at most 1.65~s). Exact causal optimization does not meet the step at this scale: on the 16-\gls{ru} layout the causal \gls{milp} needs 0.54~s per decision at 10~\glspl{ue}, 1.13~s at 20 and 5.64~s at 80 (Fig.~\ref{fig:capacity-frontiers-new}(c)), although it stays within the method-drop allowance up to 80~\glspl{ue}.

The greedy policies are the fastest (about 0.03~s per rollout) but capacity-unaware. Instant greedy is strictly feasible in every run at 2 and 5~\glspl{ue}, but in none at 20, and has the most handovers and ping-pongs (27.6 \gls{ran} handovers per \gls{ue}). The A3-inspired policy has the lowest effective latency of all methods because it makes the fewest handovers (9.6 per \gls{ue}), but it violates the \gls{prb} budgets in almost every run: its hysteresis keeps \glspl{ue} on \glspl{ru} where their own demand exceeds the 24-\gls{prb} budget, the cause of all of its overloads at 2~\glspl{ue}, whereas at 20~\glspl{ue} contention among several \glspl{ue} accounts for about half. With admission repair, the A3-inspired policy reaches 6.82~ms with a strict feasible-run rate of 40\% and instant greedy 10.38~ms with 95\%, against 6.49~ms and 95\% for the \gls{ga} (decoupled, 20~\glspl{ue}).

\section{CONCLUSION}
\label{sec:conclusion}

This paper investigated the joint assignment of \glspl{ue} to \gls{ran} chains and \gls{upf} locations in mobile Open RAN scenarios with \gls{urllc} requirements. Two anchoring models were considered. In the coupled model, the \gls{upf} follows the selected end-to-end path, so a change of path can also relocate the \gls{upf}. In the decoupled model, the \gls{upf} can be re-anchored independently of the \gls{ran} chain, which gives more flexibility to the anchoring, but also more mobility decisions to be made.

The models were evaluated with offline and causal \gls{milp} formulations, capacity-unaware greedy policies, and a causal \gls{ga} controller. With 20~\glspl{ue} and a near-zero \gls{upf} interruption of 0.01~ms, decoupled anchoring lowered the effective latency by 0.39~ms with the \gls{ga} and 0.32~ms with both \glspl{milp}; at that interruption the gain comes from anchoring the \gls{upf} at the \gls{cu}'s regional site instead of a distant core site. As the interruption grows to 100~ms, the reduction grows to 2.91~ms with the causal \gls{milp} and 3.12~ms with the \gls{ga}, because the coupled model must relocate the \gls{upf} whenever the path changes core site; at such interruptions, however, the \gls{ga}, tuned at 0.01~ms, re-anchors too often and loses its latency advantage over the causal \gls{milp}.

The runtime of the methods depends on the anchoring model. On the coupled model, the \gls{milp} formulations were faster than the \gls{ga} in all evaluated \gls{ue}-counts (5.15--5.87~s against 6.54~s per rollout with 20~\glspl{ue}). On the decoupled model it was the opposite, and the difference grows with the load: with 20~\glspl{ue}, the \gls{ga} completed the 60-step rollout in 2.23~s, against 22.44~s for the causal and 15.51~s for the offline \gls{milp}, speedups of 10.1 and 6.96 times. This speed did not cost latency relative to the causal \gls{milp}: the mean effective latency of the \gls{ga} was 6.49~ms, against 7.53~ms for the causal and 6.29~ms for the offline \gls{milp}. On the 16-\gls{ru} layout, exact causal optimization exceeded the 0.5~s step from 10~\glspl{ue}, whereas the mean decision time of the \gls{ga} stayed below it up to the frontier. Greedy policies were the fastest but, being capacity-unaware, often infeasible.

The capacity experiments showed that, under a 0.1\% allowance for both radio-forced and method drops, the radio capacity of the 4-, 16-, and 25-\gls{ru} layouts is 24, 80 and 130~\glspl{ue}, and the \gls{ga} reaches it in three of the four evaluated cases. From 16 to 25~\glspl{ru}, the radio capacity grew by about 60\% and the frontier of the \gls{ga} by about 38\%, where the controller, not the radio, becomes the limit. At the 16- and 25-\gls{ru} frontiers the mean runtime per decision of the \gls{ga} stays below the 0.5~s step, and so does its 95th percentile, although up to 8 of 180 decisions exceed it.

Future work includes reducing the decision time of the controller at high load, for example with parallel evaluation of the candidates, and extending the final repair procedure so that, when method drops appear, it can temporarily reduce the resource demand of a \gls{ue} and explore deeper displacement chains before accepting a drop. This would allow the controller to trade a limited throughput reduction for continued connectivity. Evaluation under additional traffic profiles, radio deployments, and larger network topologies would further establish the operating limits of the proposed controller.

\section*{Acknowledgment}
The authors used Anthropic's Claude and OpenAI's Codex as AI coding assistants. These tools generated part of the software used to obtain the results in Sections~\ref{sec:results} and~\ref{sec:analysis}, namely the implementation of the Genetic Algorithm controller (Section~\ref{sec:ga}), the greedy baselines (Section~\ref{sec:greedy}), the experiment pipelines, and the scripts that produce the result figures. The authors specified the models, algorithms, and experiments, and reviewed, tested, and validated all generated code and its outputs. The tools were also used to edit the language of the manuscript, to condense the abstract, and to check formatting consistency; they did not generate the technical content, results, or conclusions. The authors take full responsibility for the content of this article.

\bibliographystyle{IEEEtran}
\bibliography{Paper1}

\end{document}